\documentclass[final,1p,times]{elsarticle}
\usepackage[usenames,dvipsnames]{color}
\usepackage[normalem]{ulem}
\usepackage{bm}
\usepackage{graphicx,fancyhdr,lscape,dsfont,amsmath,amssymb} 
\usepackage{xcolor, amsthm}
\usepackage{longtable}
\usepackage{psfrag}
\usepackage{subfigure}
\usepackage{multirow}
\usepackage{stmaryrd}
\usepackage{ulem} 
\usepackage{amssymb} 
\usepackage{rotating}
\usepackage{xfrac}
\usepackage{float}
\usepackage{setspace}
\usepackage[colorlinks=true, linkcolor=blue, citecolor=blue, urlcolor=blue]{hyperref}
\usepackage{tikz}
\usetikzlibrary{arrows.meta,patterns,calc,decorations.pathreplacing}
\usepackage{booktabs}

\allowdisplaybreaks

\begin{document}

\begin{frontmatter}


\title{Harnessing Friction and Tailored Matrix Confinement for Energy Absorption and Dissipation in Re-entrant Auxetic Lattices}
\author{Ankush Yadav}
\author{Pavel I. Galich\corref{cor1}}
\affiliation{organization={ The Stephen B. Klein Faculty of Aerospace Engineering, Technion - Israel Institute of Technology},
            city={Haifa},
            postcode={3200003}, 
            country={Israel}}
\cortext[cor1]{Corresponding author}
\ead{galich.pi@technion.ac.il}

\begin{abstract}
Protective and energy-absorbing lattices are governed by an intrinsic trade-off between peak load-carrying capacity and usable deformation stroke: stiffening the architecture raises the load it can sustain but shortens the stroke over which it crushes, whereas a more compliant architecture preserves stroke at the expense of load. Effective protection requires both -- a high but controlled load sustained over a long stroke -- which cannot be achieved by moving along this trade-off curve alone. This study introduces two largely complementary mechanisms -- frictional sliding and matrix incompressibility under plane-strain confinement -- that enhance a re-entrant auxetic lattice without simply exchanging stiffness for stroke. From a classical re-entrant auxetic cell (AC), a friction-enabled cell (FAC), a reinforced cell (RAC), and their tailored-filled variants are developed. FAC improves load-carrying capacity, energy absorption, and cyclic dissipation relative to AC, whereas RAC attains the highest peak stress but collapses at small strain. Matrix filling raises post-peak capacity through incompressibility-driven confinement, but full filling suppresses sliding via mechanical locking; a tailored filling strategy is introduced to preserve sliding while retaining confinement. Among the tested configurations, the tailored-filled friction-enabled lattice demonstrates the highest absolute energy absorption and cyclic dissipation -- respective improvements of 552\% and 189\% over AC -- nearly doubling the crushing efficiency. However, the unfilled FAC remains the most mass-efficient configuration. Frictional sliding and tailored confinement act as complementary, geometrically tunable mechanisms: confinement maximizes absolute absorption and stability, while friction alone is preferable when mass efficiency is the priority.
\end{abstract}


\end{frontmatter}


\section{Introduction} \label{sec:intro}
Energy-absorbing structures are central to impact protection, crashworthiness, and shock isolation, where the essential function is not merely to absorb energy but to do so while limiting the force transmitted to the protected body or structure. This requirement exposes an intrinsic trade-off: a stiff structure carries a high peak load but crushes over only a short stroke, whereas a compliant structure preserves stroke at the cost of load. Effective protection demands both --- a high but controlled load sustained over a long deformation stroke, corresponding to a flat, elevated stress plateau and a high crushing efficiency. Auxetic geometries are attractive candidates for this purpose because they combine a lightweight cellular architecture with a negative Poisson's ratio~\cite{RLakes1987, GNGreaves2011}, which can enhance energy absorption, improve indentation resistance, provide better conformability, and enable tunable deformation behavior. These features have motivated their use in impact protection, vibration attenuation, biomedical devices, and stretchable electronics~\cite{ZhenweiWang2020, Francisco2022}, including helmets~\cite{TomFisher2026, ZhouyuShen2026}, protective pads~\cite{XiaomingWang2026}, blast- and impact-resistant panels~\cite{FengJiang2023, ZhenZou2025}, automotive crash components~\cite{AminMontazeri2024, BuyuJia2025}, stents~\cite{RezgarHasanzadeh2025, KhanishGupta2026}, scaffolds~\cite{Lecina-Tejero2025}, prosthetics~\cite{MahdiBodaghi2026}, and tactile sensors~\cite{RuihangLiu2025, Babaeihassankolou2025}. Auxetic unit cells are commonly classified as re-entrant honeycombs, rotating rigid units, chiral structures, molecular or cellular foams, and origami/kirigami-based structures~\cite{ZhenweiWang2020, Francisco2022, Sviridenko2026}. Among these, re-entrant architectures are the most widely studied because of their geometric simplicity, ease of fabrication, and strong auxetic response, and they are the focus of the present work.

\begin{figure}[H]
    \centering
    \includegraphics[width=0.95\linewidth]{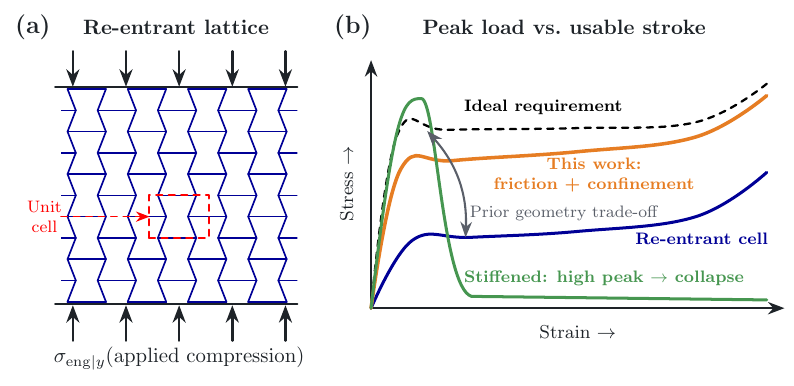}
    \caption{Design rationale for the proposed lattice. (a) Re-entrant auxetic lattice under uniaxial compression, with one representative unit cell highlighted. (b) Schematic stress--strain response showing the peak-load--versus--usable-stroke trade-off: conventional stiffening raises the peak load but promotes early collapse, whereas the present friction- and confinement-based strategy aims to sustain a higher load over a longer deformation stroke. Curves are illustrative.}
    \label{fig:intro}
\end{figure}

Re-entrant auxetic structures are particularly attractive for load-bearing and energy-absorbing applications because their response is governed primarily by bending and rotation of the inclined struts, allowing large, recoverable deformation and a favorable crushing response. The classical re-entrant architecture (see Fig.~\ref{fig:intro}(a)) was first analyzed by Gibson et al.~\cite{Gibson1982} and later by Masters and Evans~\cite{Masters1996}, who showed that the dominant deformation mode depends strongly on the strut aspect ratio $t/l$: for $t/l<0.2$ the response is mainly bending-dominated, whereas increasing the strut thickness promotes a more stretching-dominated behavior~\cite{Masters1996, XinTaoWang2017}. Because the response is governed so strongly by geometry, a large body of work has sought to improve performance by modifying the unit cell. The most common route is to add internal members to the re-entrant cell --- horizontal~\cite{Zi-XingLu2016}, vertical~\cite{ZeyaoChen2020}, sinusoidal~\cite{DongLi2018}, or rhombic~\cite{Ming-HuiFu2017, HuiFu2017, YuChen2018} struts, together with related internal or multi-lattice configurations~\cite{TarikBaran2020, HongyongJiang2020, Tatler2021, Berinskii2018}. Other studies combine different unit-cell families~\cite{HuanWang2019, MengchuanXu2019, WeiJingWang2026} or reshape the re-entrant members by introducing curvature~\cite{ChangQi2020, Etemadi2024, DongHan2025}. These works show that the response can be extensively tailored through geometry, with reported gains in stiffness, peak stress, and energy absorption.

Almost all of them, however, act through the same lever: they stiffen the cell and redirect its internal load path. This raises the peak load the cell can carry, but the added stiffness reduces how far it can deform before the inclined struts buckle. As a result, the structure tends to reach a high peak stress and then shed load rapidly, with deformation localizing into inclined, X-shaped shear bands instead of spreading into a long, stable crushing plateau. In short, these modifications mainly reposition the design along the \textit{peak-load-versus-stroke trade-off} --- a stiffer cell gains peak load but loses usable stroke, and a more compliant cell does the reverse. Sustaining a high load over a long stroke calls for a different idea: mechanisms that add energy dissipation and post-peak load retention to the cell, rather than ones that simply make its geometry stiffer (Fig.~\ref{fig:intro}(b)).

The first of these mechanisms is friction. Although internal geometric features have been used extensively to tune stiffness, strength, and crushing performance, their deliberate use to \textit{generate and control frictional energy dissipation} in re-entrant auxetic cells remains much less explored. This is an important gap because friction provides a direct route for irreversible energy loss, particularly under cyclic loading. Recent studies on frictional mechanical metamaterials have demonstrated that friction can significantly improve energy absorption across metals, ceramics, and polymers~\cite{Garland2020}. Garland et al.~\cite{Garland2020} introduced the concept of specific frictional energy, enabling direct comparison of dissipation across different architectures and showing that appropriate design can surpass the dissipation of conventional materials. Building on this concept, Jeong et al.~\cite{Jeong2025} proposed strategies to enhance frictional dissipation in both hexagonal and auxetic cells. Lv and Li~\cite{WeitaoLv2024} and Li et al.~\cite{DongwuLi2026} developed modified re-entrant geometries with frictional contact, showing that increasing friction raises stiffness, alters the negative Poisson's ratio response, and improves energy dissipation. Chen and Ma~\cite{YLChen2025} further introduced a self-tensioning friction mechanism in an auxetic metamaterial, where auxetic deformation increases the normal contact force during compression, enabling simultaneous enhancement of stiffness and frictional energy dissipation. Similarly, Patil et al.~\cite{Patil2023} used an auxetic friction cell to redirect vertical compression into contact pressure at internal sliding interfaces. Li and Li~\cite{TiantianLi2024} demonstrated a three-dimensional tiled metamaterial with pronounced hysteresis arising from frictional interactions, while McCrary et al.~\cite{McCrary2022} reported bidirectional frictional dissipation together with an optimization framework for maximizing it. Motivated by these studies, the present work develops a friction-enabled re-entrant auxetic cell in which an additional internal member is introduced not merely to modify the load path, but to create contact, increase the normal reaction force, and enhance frictional dissipation.

The second mechanism is matrix confinement. Even when a re-entrant lattice reaches a high peak load, its
\textit{post-yield response is often unstable}: once the struts begin to collapse, the stress drops sharply, which lowers the crushing efficiency and limits the energy absorbed over large strains~\cite{JianjunZhang2020}. Because crashworthiness depends on sustaining a stable plateau and not only on the peak load, this post-yield response is just as important as the peak itself. A common remedy is to fill the lattice with a soft polymer such as plastic, rubber, or foam~\cite{QifangHu2024}. Filling is especially effective for an auxetic lattice: its negative Poisson's ratio makes the lattice contract laterally under compression, placing the embedded matrix in a state of biaxial compression, and the near-incompressible polymer resists this squeezing by building up a confining hydrostatic pressure that supports the struts and raises the load the cell can carry~\cite{Tiantian2018}. The matrix also changes how the struts deform: when a stiff periodic network is embedded in a soft matrix, its members buckle cooperatively into controlled --- and sometimes sequential --- patterns whose onset strain is governed by the cell geometry and the matrix-to-strut stiffness ratio~\cite{JianLi2018,Galich2018ijes, Galich2021}, instead of collapsing abruptly into a single localized band. In auxetic metal lattices this stabilizing effect has been observed directly: a compliant filler defers the critical shear band and suppresses the nodal cracking seen in unfilled lattices, thereby delaying failure~\cite{Albertini2025}.

The strength of this confinement effect depends directly on the auxeticity. Chen and Portela~\cite{Chen2025} showed that filling a re-entrant (auxetic) lattice raised its load-carrying capacity by about 171\%, against only roughly 36\% for an equivalent conventional (positive Poisson's ratio) lattice, precisely because the negative Poisson's ratio drives a much larger confining pressure into the matrix. 
The same principle extends beyond soft polymers. Interpenetrating-phase composites, in which a continuous lattice is embedded in a load-bearing matrix, redistribute stress and delocalize failure, thereby achieving high specific energy absorption. Metallic systems, such as 3D-printed steel lattices infiltrated with molten aluminum, likewise exhibit tailorable strength and exceptional damage tolerance~\cite{Pawlowski2017}. Taken together, these studies establish matrix confinement as a second, distinct route to better performance: one that primarily improves post-peak load retention and deformation stability, and that complements frictional dissipation.

The central idea of this study is to combine these two mechanisms --- frictional dissipation and matrix confinement --- within a single re-entrant architecture. To this end, unfilled and filled re-entrant configurations are investigated to determine how the internal geometry, the frictional interaction, and the matrix filling influence stiffness, deformation mode, energy absorption, energy dissipation, and crushing efficiency. The aim is to identify the geometric parameters that govern each mechanism and to use them to improve the overall mechanical performance of re-entrant auxetic lattices. The remainder of the paper is organized as follows. Section~\ref{sec:design_strat} presents the design methodology and shows how friction and matrix confinement are incorporated into the re-entrant unit cell. Section~\ref{sec:theory_frame} develops the theoretical models for the effective elastic properties of the proposed lattices. Section~\ref{sec:exp_method} describes the fabrication procedure, material characterization, and plane-strain compression tests. Section~\ref{sec:numerical_model} presents the finite element framework, including the boundary conditions and constitutive models. Section~\ref{sec:result} reports the results, beginning with validation of the analytical predictions in the elastic regime, followed by the monotonic and cyclic responses of the unfilled and filled lattices, and finally a parametric study of how the internal geometry controls friction enhancement. Section~\ref{sec:conclusion} summarizes the main findings.

\section{Design Strategies for Performance Enhancement}
\label{sec:design_strat}
\begin{figure}[H]
\centering
\includegraphics[width=0.99\linewidth]{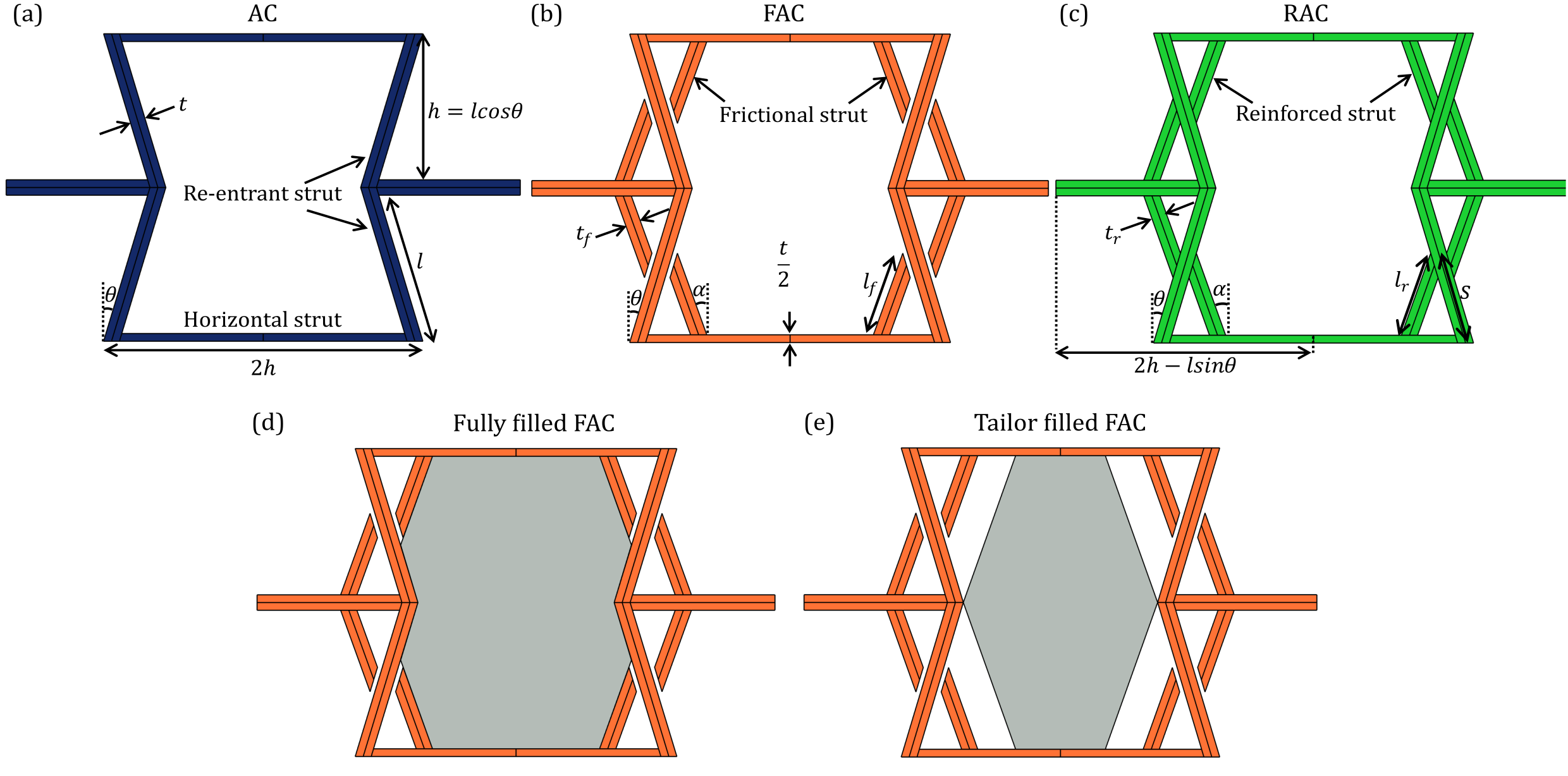}
\caption{Unit-cell configurations. (a) AC, (b) FAC with an added frictional strut, and (c) RAC with a bonded reinforced strut, showing the geometric parameters. Unless stated otherwise, $h=l\cos\theta=10$~mm, $t=t_f=t_r=1$~mm, $\theta = 17^\circ$, $\alpha=20^\circ$, $b=10$~mm, $l_f = \tfrac{l}{2}\tfrac{\cos\theta}{\cos\alpha}$, and $l_r > l_f$. Matrix-filling strategies, illustrated for FAC: (d) fully filled, and (e) tailored-filled.}
\label{fig:geo_design}
\end{figure}

This section presents the geometric design strategies used to enhance the mechanical performance of the re-entrant lattice. Starting from the classical re-entrant auxetic unit cell, two complementary enhancement mechanisms are considered. The first is friction-induced dissipation, achieved through controlled contact and sliding between an added internal member and the re-entrant strut. The second is incompressibility-driven confinement, achieved by introducing a soft elastomeric matrix within the lattice. To enable consistent analytical, numerical, and experimental comparisons, a reference unit-cell geometry is first defined. The unit cell consists of a horizontal strut of total length $2h$ and two identical inclined re-entrant struts of length $l$, oriented at an initial angle $\theta$ from the vertical (see Fig.~\ref{fig:geo_design}(a)).

\subsection{Friction-based enhancement}
\label{subsec:design_strat_fric}

In the classical re-entrant auxetic cell (AC), the global response is governed mainly by bending of the inclined re-entrant struts, which produces the characteristic negative Poisson's ratio. The present design exploits this bending-dominated deformation by introducing an internal member that contacts the re-entrant strut during compression and permits relative sliding. This member is termed the \textit{frictional strut}, and the resulting configuration is the \textit{friction-enabled auxetic cell (FAC)} (Fig.~\ref{fig:geo_design}(b)). One end of the frictional strut is oriented parallel to the re-entrant strut to form the contact face, while the other is connected to the horizontal strut at an inclination $\alpha$ from the vertical; its length is denoted by $l_f$.

As the cell compresses, rotation of the re-entrant strut establishes contact and generates a normal force $N_c$. During sliding, the tangential Coulomb force reaches $\mu N_c$, converting part of the external work into irreversible frictional loss. The contact orientation and the fraction of the applied load transmitted through the frictional branch jointly regulate the normal force and the resulting dissipation. This geometry-based control follows the broader frictional-design principle employed by Garland et al.~\cite{Garland2020} and Chen and Ma~\cite{YLChen2025}. Useful frictional enhancement requires sufficient contact force for dissipation while retaining the compliance and available travel needed for sustained sliding. The frictional-strut geometry is accordingly designed to establish contact at a suitable location along the re-entrant member while avoiding premature geometric locking.

The reinforced auxetic cell (RAC) provides the corresponding bonded reference configuration. In RAC, the added member is rigidly connected to the re-entrant strut, suppressing sliding by construction (Fig.~\ref{fig:geo_design}(c)). Frictional dissipation is absent, and the member acts entirely as structural reinforcement by modifying the load path and activating a substantially stiffer response. The bonded member, of length $l_r$ and inclination $\alpha$, is termed the \textit{reinforced strut}. Because the reinforcement attaches farther along the re-entrant strut than the frictional contact, $l_r$ is comparable to but somewhat longer than $l_f$. RAC represents the physical no-sliding counterpart of FAC and allows the consequences of replacing compliant frictional sliding with bonded reinforcement to be assessed directly.

\subsection{Incompressibility-based enhancement}
\label{subsec:design_strat_incom}

In addition to friction-induced dissipation, the mechanical response can be
enhanced by embedding the lattice in a compliant elastomeric matrix.
Polymer-filled lattices have demonstrated improved energy absorption and
delayed failure compared with their unfilled counterparts
~\cite{Albertini2025,Yingying2019,Albertini2021}. The filled structure behaves
as a composite whose response depends on the lattice, the matrix, and their
mechanical interaction. The matrix modulus is selected far below
that of the lattice to limit direct elastic reinforcement and preserve the
predominantly bending-driven deformation of the struts
~\cite{XiangPeng2020}. Interfacial and matrix-induced changes in the lattice
kinematics are not separated quantitatively; the intended enhancement arises
primarily from confinement of the nearly incompressible matrix.

The confinement mechanism follows from the incompatible lateral motions of
the two constituents. Under vertical compression, the re-entrant lattice
contracts laterally because of its auxetic kinematics, whereas an
unconstrained nearly incompressible matrix tends to expand laterally to
accommodate the imposed shortening. Interaction between the lattice and the
matrix restricts both motions. In the present 2D plane-strain formulation,
the additional condition $\varepsilon_z=0$ prevents the matrix from relieving
this constraint through out-of-plane deformation. Under this constraint, its volume
ratio remains close to unity and a compressive pressure field develops,
\begin{equation}
p_h=-\frac{1}{3}\operatorname{tr}\boldsymbol{\sigma}_m,
\label{eq:matrix_hydrostatic_pressure}
\end{equation}
where $\boldsymbol{\sigma}_m$ is the Cauchy stress in the matrix. This constraint pressure contributes to the vertical reaction force and sustains the macroscopic stress after the initial lattice peak, thereby increasing the mean crushing stress and the absorbed energy.

\subsection{Tailored filling strategy}
\label{subsec:design_strat_tlfl}
\begin{figure}[H]
\centering
\includegraphics[width=0.94\linewidth]{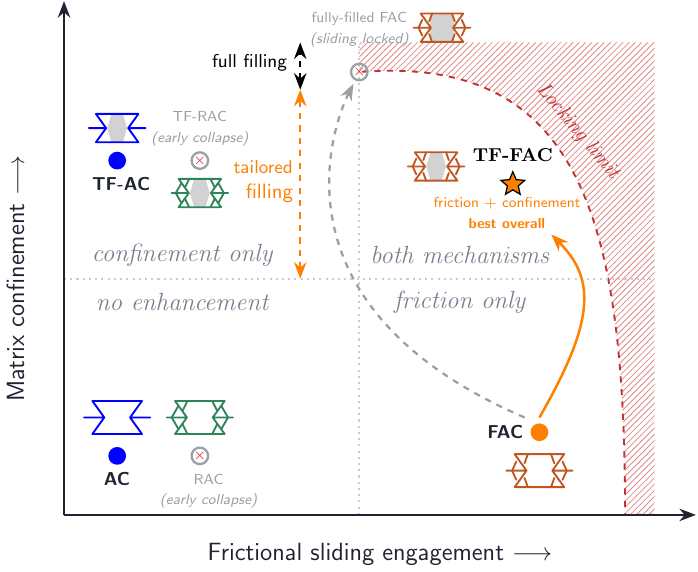}
\caption{Mechanism based design hypothesis map for the six configurations; the axes indicate expected mechanism engagement rather than measured quantities. AC engages neither mechanism, whereas TF-FAC combines frictional sliding and matrix confinement; full filling locks sliding (hatched region). RAC and TF-RAC represent bonded reinforcement, increasing peak load at the expense of usable deformation stroke.}
\label{fig:mech-map}
\end{figure}

Although full filling maximizes the volume of matrix available for confinement, the resulting constraint can elevate the mean stress and increase the risk of stress concentration and premature lattice fracture. In FAC, the matrix surrounding the contact region can additionally restrict the relative motion required for frictional sliding and promote early mechanical locking (Fig.~\ref{fig:geo_design}(d)). This represents the same sliding-to-locked transition identified in Section~\ref{subsec:design_strat_fric}, but is triggered by the matrix rather than by the contact geometry. To mitigate these limitations, a tailored filling (TF) strategy is proposed, in which the spatial distribution of the soft matrix is selectively controlled rather than allowed to fully occupy the unit cell. Concretely, the matrix is withheld from the region adjacent to the frictional contact to preserve a sliding clearance, while being retained in the cell interior to sustain volumetric confinement (Fig.~\ref{fig:geo_design}(e)). This preserves controlled sliding in FAC while still exploiting matrix-induced triaxial constraint. Applying tailored filling to the three base cells yields six configurations in total; their added members, sliding conditions, matrix distributions, and intended dominant mechanisms are summarized in the mechanism based design-hypothesis map in Fig.~\ref{fig:mech-map} and in Table~\ref{tab:configs}.

\begin{table}[H]
\centering
\caption{Summary of the investigated configurations.}\label{tab:configs}
\begin{tabular}{lcccl}
\toprule
Config. & Added member & Sliding & Matrix & Dominant mechanism\\
\midrule
AC     & --               & --  & --       & Bending (baseline)\\
FAC    & Frictional strut & Yes & --       & Frictional dissipation\\
RAC    & Reinforced strut     & No  & --       & Reinforcement (stiffening)\\
TF-AC  & --               & --  & Tailored & Volumetric confinement\\
TF-FAC & Frictional strut & Yes & Tailored & Friction $+$ confinement\\
TF-RAC & Reinforced strut     & No  & Tailored & Reinforcement $+$ confinement\\
\bottomrule
\end{tabular}
\end{table}

\section{Theoretical Framework for Re-entrant Architectures}
\label{sec:theory_frame}
This section develops closed-form expressions for the effective in-plane Young's modulus and Poisson's ratio of the AC, FAC, and RAC cells. The analytical model complements the finite element simulations by identifying the geometric parameters governing stiffness, auxeticity, and friction-induced enhancement. The struts are modeled as Euler--Bernoulli beams under small deformation, and the effective properties are obtained from equilibrium and Castigliano's theorem. Detailed derivations are provided in~\ref{app:derivations}; here, only the resulting closed-form expressions and their physical interpretation are presented. 

The analysis is written in terms of the nondimensional parameters
\begin{equation}
\bar h=\frac{h}{l}, \qquad
\bar t=\frac{t}{l}, \qquad
\bar t_f=\frac{t_f}{l}, \qquad
\bar t_r=\frac{t_r}{l}, \qquad
\bar l_f=\frac{l_f}{l}, \qquad
\bar l_r=\frac{l_r}{l}, \qquad
\varphi=\frac{s}{l},
\end{equation}
which represent the normalized horizontal member half-length, strut thicknesses, added-member lengths, and contact location, with $\varphi_f$ and $\varphi_r$ denoting the values of $\varphi$ at the FAC frictional contact and the RAC reinforcement attachment, respectively. These quantities provide a convenient basis for comparing the AC, FAC, and RAC architectures and for identifying the geometric groups that control their response. Throughout, the struts are taken to have rectangular cross-sections, so that $I=bt^{3}/12$ and $A=bt$ (with $t$ replaced by $t_f$ or $t_r$ for the frictional and reinforced struts); the derivations are otherwise general in the cell geometry.

\subsection{Unit-cell geometry and macroscopic measures}
\label{subsec:theory_frame_uc}
For analytical convenience, a quarter unit cell is used. Its undeformed height and width are
\begin{equation}
H=l\cos\theta,
\qquad
W=2h-l\sin\theta
=l(2\bar h-\sin\theta),
\label{eq:cell_dimensions_main}
\end{equation}
where the geometric parameters are defined in Section~\ref{sec:design_strat}. The macroscopic engineering strains and effective in-plane Poisson's ratio are defined as
\begin{equation}
 \epsilon_{\mathrm{eng|y}}=\frac{\delta H}{H},
\qquad
\epsilon_{\mathrm{eng}|x}=\frac{\delta W}{W},
\qquad
\nu_{yx}=-\frac{\epsilon_{\mathrm{eng}|x}}{ \epsilon_{\mathrm{eng}|y}}.
\label{eq:macroscopic_strains_main}
\end{equation}
If \(F\) is the resultant vertical force transmitted through the quarter cell, the homogenized engineering stress is
\begin{equation}
\sigma_{\mathrm{eng}|y}
=
\frac{F}{bW}
=
\frac{F}{bl(2\bar h-\sin\theta)},
\label{eqn:sigma_y}
\end{equation}
with \(b\) denoting the out-of-plane thickness. The effective modulus is then
\begin{equation}
E_y = \frac{\sigma_{\mathrm{eng}|y}}
{\left|\epsilon_{\mathrm{eng}|y}\right|}.
\end{equation}
These measures are evaluated below for each configuration.

\subsection{Classical cell (AC)}
\label{subsec:theory_frame_AC}
The AC cell provides the baseline re-entrant mechanism against which the FAC and RAC architectures are compared. Its deformation is governed by a single small rotation $\delta\theta$ of the inclined strut, which determines the macroscopic strains and the effective Poisson's ratio,
\begin{equation}
\epsilon_{\mathrm{eng}|y}
=
-\tan\theta\,\delta\theta,
\qquad
\epsilon_{\mathrm{eng}|x}
=
-\frac{l\cos\theta}{2h-l\sin\theta}\,\delta\theta
=
-\frac{\cos\theta}{2\bar h-\sin\theta}\,\delta\theta.
\end{equation}
Hence,
\begin{equation}
\nu_{yx}^{\mathrm{AC}}
= -\frac{\epsilon_{\mathrm{eng}|x}}{\epsilon_{\mathrm{eng}|y}}
= -\frac{\cos\theta}{\left( 2\bar h-\sin\theta \right)\tan\theta}.
\label{eq:nuyx_AC_main}
\end{equation}
Accounting for both axial and bending compliance of the inclined strut, as derived in ~\ref{app:AC}, gives the normalized effective modulus
\begin{equation}
\frac{E_{y}^{\mathrm{AC}}}{E}
=
\frac{\bar t^{3}\cos\theta}
{\left(2\bar h-\sin\theta \right)\left(\bar t^{2}\cos^2\theta+\sin^2\theta\right)},
\label{eq:Ey_AC_nondim_main}
\end{equation}
where $E$ is the base material modulus. The denominator of Eq.~\eqref{eq:Ey_AC_nondim_main} separates the axial and bending compliance contributions through the terms $\bar t^{2}\cos^2\theta$ and $\sin^2\theta$, respectively. For slender struts, where $\sin\theta\gg\bar t\cos\theta$, bending dominates and the modulus follows the classical cellular scaling $E_y^{\mathrm{AC}}/E\sim\bar t^3$. The same rotation that generates this high compliance also produces the negative Poisson's ratio in Eq.~\eqref{eq:nuyx_AC_main}. Restraining this rotational mechanism increases the load-carrying response but reduces the associated auxetic motion, which motivates the sliding and bonded configurations considered next. 

\subsection{Friction-enabled cell (FAC)}
\label{subsec:theory_frame_FAC}

The FAC cell is designed to decouple the preservation of auxetic rotation from the increase in load-carrying capacity, two effects that are normally coupled in reinforced re-entrant cells. Before contact, the frictional struts are kinematically inactive, and the cell follows the same single-rotation mechanism as AC. The strains and Poisson's ratio remain identical to those of the AC cell,
\begin{equation}
\nu_{yx}^{\mathrm{FAC}}
=
\nu_{yx}^{\mathrm{AC}}.
\end{equation}

The expressions that follow apply to the post-contact regime. After contact, the frictional struts provide a compliant lateral restraint at the contact nodes. Unlike a rigid bond, contact does not arrest the auxetic motion because sliding remains permitted. It only partially opposes the lateral contraction, so that the magnitude of the negative Poisson's ratio is reduced. Within the reduced lateral-stiffness approximation derived
in~\ref{app:FAC}, the post-contact Poisson's ratio is estimated as 
\begin{equation}
\nu_{yx}^{\mathrm{FAC}}
\simeq
\frac{\nu_{yx}^{\mathrm{AC}}}{1+\zeta_f}
=
-\frac{\cos\theta}
{\left(1+\zeta_f\right)
\left(2\bar h-\sin\theta\right)\tan\theta}.
\label{eq:nuyx_FAC_post}
\end{equation}
where $\zeta_f=k_2/k_1$, with $k_1$ denoting the lateral stiffness of the AC mechanism and \(k_2\) denoting the projected restraint stiffness of the contacted frictional strut. Hence, \(\zeta_f\) measures the reduction in auxeticity caused by contact. The limit \(\zeta_f=0\) recovers the freely rotating AC mechanism, whereas \(\zeta_f\rightarrow\infty\) gives a rigidly constrained, RAC-like response with \(\nu_{yx}^{\mathrm{FAC}}\rightarrow0\).

The restraint parameter can be written directly in terms of the cell geometry. For slender struts, the axial contribution to the AC compliance is negligible, and the restraint parameter reduces to
\begin{equation}
\zeta_f
\simeq
\frac{1}{4}\,
\varphi_f^2
\frac{E_fI_f}{EI}
\left(
\frac{l}{l_f}
\right)^3
\cos^2(\theta+\alpha).
\label{eq:zeta_fac_slender}
\end{equation}
For rectangular struts of equal out-of-plane thickness, \(I_f/I=(t_f/t)^3\). Taking \(E_f=E\) gives the design form
\begin{equation}
\zeta_f
\simeq
\frac{1}{4}\, \varphi_f^2 \left(\frac{t_f}{t}\right)^3 \left(\frac{l}{l_f}\right)^3 \cos^2(\theta+\alpha)
=
\frac{1}{4}\, \varphi_f^2
\left(\frac{t_fl}{tl_f}\right)^3
\cos^2(\theta+\alpha).
\label{eq:zeta_fac_design}
\end{equation}
The reduction in auxeticity is governed primarily by the relative slenderness \(t_fl/(tl_f)\), which enters at the third power. A longer or thinner frictional strut preserves AC-like auxeticity, whereas a shorter or thicker strut moves the response toward the RAC limit.

The primary post-contact role of the frictional struts is to provide an additional vertical load path while only modestly restraining the auxetic kinematics. Treating the re-entrant and frictional paths as parallel branches with a common vertical shortening, and taking \(E_f=E\), \(A_f=A\), and \(I_f=I\), the vertical equilibrium and compatibility conditions derived in~\ref{app:FAC} give
\begin{equation}
\frac{E_y^{\mathrm{FAC}}}{E}
=
\frac{\bar t^3\cos\theta}
{2\bar h-\sin\theta}
\left[
\frac{1}
{\bar t^2\cos^2\theta+\sin^2\theta}
+
\frac{1}
{2\bar l_f\bar t^2\cos^2\alpha
+8\bar l_f^3\sin^2\alpha}
\right].
\label{eq:Ey_FAC_nondim_main}
\end{equation}
The two terms represent the stiffness contributions of the re-entrant and frictional load paths, respectively. Shortening the frictional struts reduces their axial and bending compliances and increases the recoverable post-contact stiffness. The angle \(\alpha\) controls the balance between axial and bending deformation; retaining both contributions keeps Eq.~\eqref{eq:Ey_FAC_nondim_main} finite as \(\alpha\rightarrow0\).

During sliding, friction adds a non-conservative resistance to the recoverable elastic response. The work balance derived in~\ref{app:FAC} gives
\begin{equation}
E_{y,\mathrm{app}}^{\mathrm{FAC}}
\simeq
E_y^{\mathrm{FAC}}
\left(
1+2\mu\kappa_N\varphi_f\sec\theta
\right),
\label{eq:Ey_FAC_app}
\end{equation}
where the normal-force transfer coefficient is
\begin{equation}
\kappa_N
=
\frac{
\bar t^2\cos^2\theta+\sin^2\theta
}{
\left[
\bar t^2\cos^2\theta+\sin^2\theta
+2\bar l_f\bar t^2\cos^2\alpha
+8\bar l_f^3\sin^2\alpha
\right]
\left(
\sin\theta+\mu\cos\theta
\right)
}.
\label{eq:kappa_N}
\end{equation}
Eqs.~\eqref{eq:Ey_FAC_app} and~\eqref{eq:kappa_N} show that frictional strengthening increases with $\mu$ and with the load fraction transferred through the frictional path. A shorter or stiffer frictional strut increases this load fraction and hence both the recoverable stiffness and frictional resistance. The angle $\alpha$ controls the axial--bending compliance of the frictional path, whereas $\theta$ governs the conversion of its vertical branch force into the normal contact reaction. These gains must be balanced against the associated increase in $\zeta_f$, which reduces the magnitude of the auxetic response. Eq.~\eqref{eq:Ey_FAC_app} applies only while both interfaces remain closed and undergo sustained sliding; the transition to sticking is governed by the local Coulomb contact conditions.

\subsection{Reinforced cell (RAC)}
\label{subsec:theory_frame_RAC}

The RAC cell represents the bonded limit of the present design family. Rigid attachment of the added struts suppresses sliding and strongly restrains the differential rotation responsible for the single-rotation auxetic mechanism of AC. In the idealized bending-suppressed limit, the lateral displacement associated with this mechanism becomes negligible,
\begin{equation}
\delta W_{\mathrm{bend}}\simeq0,
\qquad
\nu_{yx}^{\mathrm{RAC}}\big|_{\mathrm{bend}}\rightarrow0,
\label{eq:nuyx_RAC_bend}
\end{equation}
corresponding to the limiting case of an increasingly strong FAC restraint, $\zeta_f\rightarrow\infty$, in Eq.~\eqref{eq:nuyx_FAC_post}.

A finite lateral strain remains possible through axial deformation of the bonded reinforcements. Under vertical compression, the axial component of the reinforcement deformation produces an outward displacement of each attachment point. The contributions from the two symmetric reinforcements add, giving the axial-splay estimate derived in~\ref{app:RAC},
\begin{equation}
\nu_{yx}^{\mathrm{RAC}}
\simeq
\frac{2\varphi_r\cos\theta\cos\alpha\sin\alpha}
{2\bar h-\sin\theta}.
\label{eq:nuyx_RAC}
\end{equation}
The residual Poisson's ratio of RAC does not originate from the re-entrant bending mechanism; it is a leading-order axial-projection effect introduced by the bonded reinforcements.

Bonding also changes the dominant stiffness scale. Unlike AC and FAC, RAC does not retain a single-degree-of-freedom deformation mode because its response depends on the coupled translations and rotations of the complete bonded frame. A compact energy expression based on a single generalized rotation is not mechanically admissible. The axial deformation of the re-entrant and reinforced struts provides the following leading-order, stretching-dominated estimate:
\begin{equation}
\bar{E}_y^{\mathrm{RAC}} \simeq
\frac{\cos\theta}{2\bar{h}-\sin\theta}
\left[\bar{t}\cos^2\theta
+ 2\,\frac{E_r}{E}\,\frac{\bar{t}_r}{\bar{l}_r}\,\varphi_r^{2}\cos^2\alpha\right].
\label{eq:Ey_RAC_nondim_equal}
\end{equation}
Eq.~\eqref{eq:Ey_RAC_nondim_equal} identifies the stretching-dominated scaling
\begin{equation}
\bar E_y^{\mathrm{RAC}}\sim\bar t,
\end{equation}
in contrast to the bending-dominated AC scaling $\bar E_y^{\mathrm{AC}}\sim\bar t^3$. It is not used as a complete quantitative prediction because the RAC stiffness also depends on coupled bending, rotational restraint at the bonded intersections, and deformation of the horizontal members. Within the selected reference geometry, RAC provides the stiffest response of the three cell designs, but this increased stiffness is accompanied by suppression of auxetic deformation and a reduction in recoverable stroke.
\subsection{Analytical comparison for the reference geometry}
\label{subsec:theory_frame_special}

The analytical expressions are now specialized to the reference geometry adopted throughout the finite element simulations and experiments (Fig.~\ref{fig:geo_design}),
\begin{equation}
h=l\cos\theta,
\qquad
t=t_f=t_r
\qquad\Longrightarrow\qquad
\bar h=\cos\theta,
\qquad
\bar t=\bar t_f=\bar t_r.
\label{eq:reference_geometry}
\end{equation}
The corresponding effective Poisson's ratios are
\begin{equation}
\nu_{yx}^{\mathrm{AC}}
=
-\frac{1}
{\left(2-\tan\theta\right)\tan\theta},
\qquad
\nu_{yx}^{\mathrm{FAC}}
=
\frac{\nu_{yx}^{\mathrm{AC}}}
{1+\zeta_f},
\qquad
\nu_{yx}^{\mathrm{RAC}}
\approx
\frac{\varphi_r\sin2\alpha}
{2-\tan\theta}.
\label{eq:nu_special}
\end{equation}
Thus, FAC retains most of the auxetic response through compliant contact, whereas the bonded reinforcement in RAC suppresses the bending-induced auxetic mechanism and produces a positive axial-splay contribution.

Introducing $\bar E_y=E_y/E$, the effective moduli reduce to
\begin{align}
\bar E_y^{\mathrm{AC}}
&=
\frac{\bar t^3}
{\left(2-\tan\theta\right)
\left(
\bar t^2\cos^2\theta+\sin^2\theta
\right)},
\nonumber\\[2mm]
\bar E_y^{\mathrm{FAC}}
&=
\frac{\bar t^3}
{2-\tan\theta}
\left[
\frac{1}
{\bar t^2\cos^2\theta+\sin^2\theta}
+
\frac{1}
{2\bar l_f\bar t^2\cos^2\alpha
+8\bar l_f^3\sin^2\alpha}
\right],
\nonumber\\[2mm]
\bar E_y^{\mathrm{RAC}}
&\simeq
\frac{\bar t}{2-\tan\theta}
\left[
\cos^2\theta
+
\frac{2\varphi_r^2}{\bar l_r}\cos^2\alpha
\right].
\label{eq:Ey_special}
\end{align}
AC is bending dominated and follows the characteristic $\bar t^3$ scaling. FAC increases the recoverable stiffness by adding a second compliant load path while retaining the auxetic mechanism. RAC introduces axial terms proportional to $\bar t$, marking the transition to a stretching-dominated response.  For the selected reference geometry, the analytical estimates predict
\begin{equation}
\bar E_y^{\mathrm{AC}}
<
\bar E_y^{\mathrm{FAC}}
<
\bar E_y^{\mathrm{RAC}}, 
\end{equation}
corresponding to the progression from the compliant bending-dominated AC,
through the sliding FAC with an additional elastic load path, to the
stretching-dominated RAC. These compact expressions establish the theoretical baseline against which the finite element simulations and experimental measurements are compared in the following sections.

\section{Fabrication and testing}
\label{sec:exp_method}
This section describes the fabrication of the lattice specimens, the characterization of the constituent materials, and the experimental setup used to approximate the plane-strain condition of the finite element simulations.

\subsection{Fabrication}
\label{subsec:exp_fab}
All lattice specimens were fabricated by fused filament fabrication (FFF) on a commercial Bambu Lab X1C printer. The filament was Iron-PLA (Amolen), a composite of a polylactic acid (PLA) matrix filled with iron powder (manufacturer-specified $\approx 20\%$ by weight). CAD models were prepared in SolidWorks, exported as STL, and sliced in Bambu Studio with a layer height of $0.2~\mathrm{mm}$ and $100\%$ rectilinear infill. Printing parameters were held identical across all configurations to minimize fabrication-induced variability. Each specimen comprised an $m_x\times m_y = 4\times5$ array of unit cells, with $m_y=5$ along the loading direction and $m_x=4$ along the width direction.

For the composite configurations, a room-temperature-vulcanizing (RTV) silicone rubber matrix was used. Tailored-filled (TF) inserts were produced by molding into FFF-printed molds of the TF geometry: Part A and Part B were mixed in a $1{:}1$ weight ratio, stirred until visually homogeneous, poured, and cured under ambient conditions without vacuum degassing. After curing, each insert was demolded and placed into the AC, FAC, and RAC lattices.

\subsection{Physical testing}
\label{subsec:exp_phytest}
Material characterization and lattice compression were performed on a Shimadzu EZ-LX universal testing machine (UTM) under displacement control at a constant crosshead speed of $5~\mathrm{mm/min}$.

\subsubsection{Material characterization}
The densities of the printed Iron-PLA and the molded silicone were obtained from $\rho_s = m/V$, with mass $m$ measured on a precision balance and volume $V$ from measured specimen dimensions.

\begin{figure}
\centering
\includegraphics[width=1\linewidth]{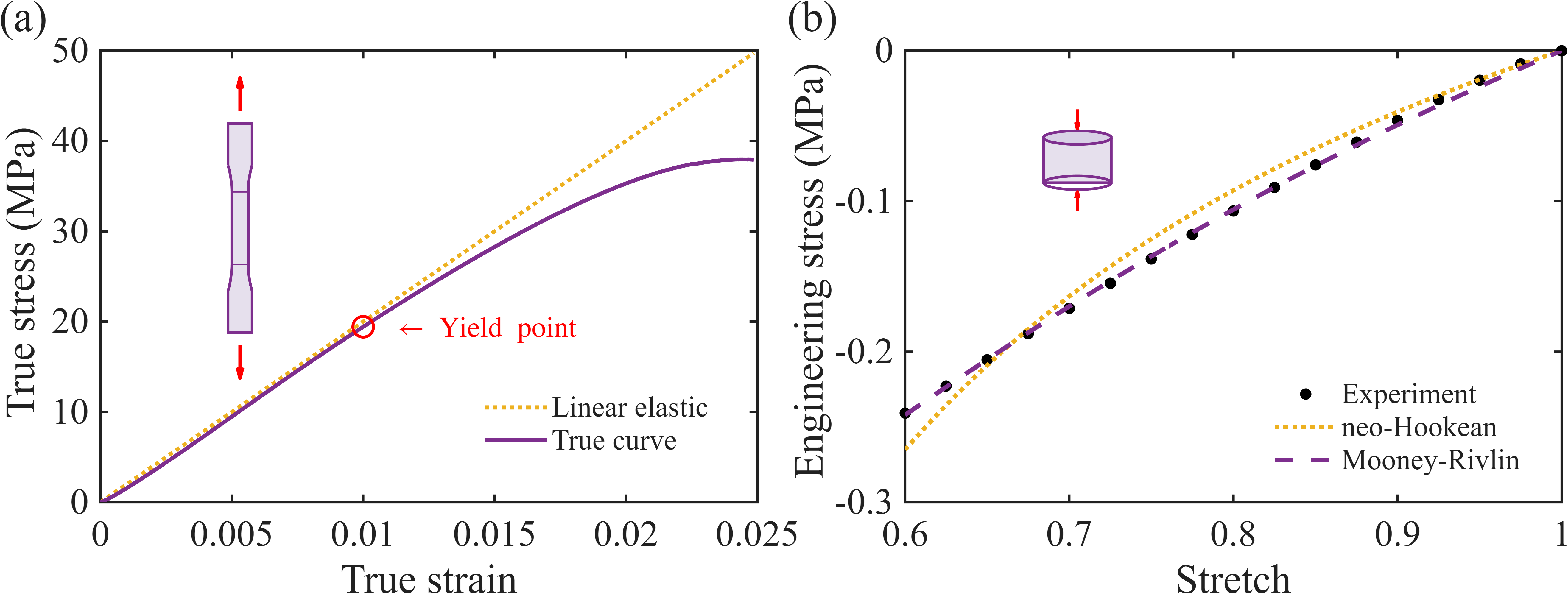}
\caption{Constituent material characterization. (a) Mean tensile response of Iron--PLA (solid), linear-elastic fit (dotted), and yield point ($\epsilon_{\mathrm{y0}}=0.01$, $\sigma_{\mathrm{y0}}=19.42~\mathrm{MPa}$). (b) Silicone-rubber compression data (markers) with incompressible neo--Hookean (dotted) and Mooney--Rivlin (dashed) fits.}
\label{fig:material-test}
\end{figure}

Iron--PLA was characterized by uniaxial tensile testing of five ASTM D638 Type~I dog-bone specimens, and the reported response was averaged over the five tests (Fig.~\ref{fig:material-test}(a)). The material behaves linearly up to a true strain of approximately \(0.01\), giving an average Young's modulus of \(E_0=2~\mathrm{GPa}\) and an initial yield stress of \(\sigma_{\mathrm{y0}}=19.42~\mathrm{MPa}\). Beyond yielding, the true stress--strain response exhibits isotropic hardening. The same constitutive response is assumed in tension and compression. This approximation is considered reasonable because the lattice response is governed primarily by bending of the re-entrant struts. The measured value $E_0$ is the three-dimensional Young's modulus obtained
from the uniaxial tensile tests. Under the plane-strain condition imposed on
the lattice, the corresponding modulus entering the analytical beam strain
energy is
\begin{equation}
E_{\mathrm{ps}}=\frac{E_0}{1-\nu^2}.
\label{eq:plane_strain_beam_modulus}
\end{equation}
Accordingly, $E$, $E_f$, and $E_r$ in the analytical framework and in~\ref{app:derivations} denote the corresponding plane-strain beam moduli. Because all struts are made from the same Iron--PLA, $E=E_f=E_r=E_{\mathrm{ps}}$. Using $E_0=2~\mathrm{GPa}$ and $\nu=0.33$ gives $E_{\mathrm{ps}}=2.244~\mathrm{GPa}$. In contrast, the finite element model takes $E_0$ and $\nu$ as the three-dimensional material inputs and enforces plane strain through the constraint $\varepsilon_z=0$.

The silicone matrix was characterized by uniaxial compression of cylindrical specimens (\(15~\mathrm{mm}\) diameter and \(15~\mathrm{mm}\) height). The measured $F-\delta$ response was converted into engineering stress and stretch using the initial specimen dimensions. The experimental data were then fitted with incompressible neo--Hookean and Mooney--Rivlin hyperelastic models over the stretch range \(\lambda\in[0.6,1]\), representative of the deformation experienced by the confined matrix (Fig.~\ref{fig:material-test}(b)). The Mooney--Rivlin model provided the best agreement with the experimental response, as indicated by the highest coefficient of determination (\(R^2\)), and was adopted for the finite element simulations. The corresponding material parameters are reported in Section~\ref{sec:numerical_model}.

\subsubsection{Plane-strain setup}
\begin{figure}[H]
\centering
\includegraphics[width=0.98\linewidth]{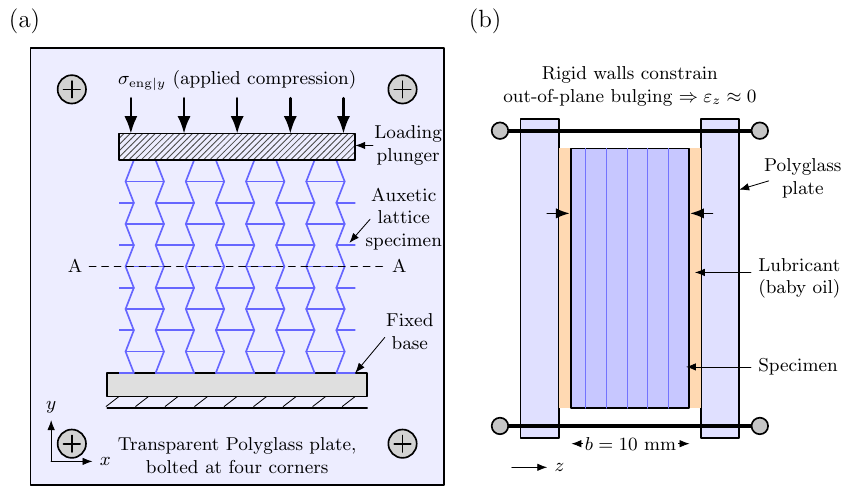}
\caption{Plane-strain test setup. (a) Front view: the lattice is compressed inside a transparent rigid fixture with free in-plane edges. (b) Section A--A: lubricated bolted plates constrain the thickness to $b=10~\mathrm{mm}$, enforcing $\varepsilon_z\approx0$.}
\label{fig:plane-strain-setup}
\end{figure}

To measure the effective in-plane properties under the plane-strain condition assumed in the simulations, lattice specimens were compressed inside a transparent, rigid Polyglass fixture (Fig.~\ref{fig:plane-strain-setup}). The fixture walls were thick and bolted at all four corners, so that they remained effectively rigid and did not bulge out-of-plane under load; the specimen thickness was thereby held at $b=10~\mathrm{mm}$, giving $\varepsilon_z\approx0$ in the central region. Load was applied through a custom 3D-printed plunger sized to slide within the fixture, and a thin layer of lubricant (baby oil) was applied to the wall--specimen interfaces to minimize wall friction and keep the measured force representative of the in-plane response.

The force--displacement ($F$--$\delta$) response was recorded and converted to engineering stress--strain using
\begin{equation}
\sigma_{\mathrm{eng}|y} = \frac{F}{b\,L_x},
\qquad
\epsilon_{\mathrm{eng}|y} = \frac{\delta}{L_y},
\qquad
L_x = m_x(2W),
\qquad
L_y = m_y(2H),
\label{eq:exp_sig_eps}
\end{equation}
where $m_x=4$ and $m_y=5$ are the numbers of unit cells across the width and along the loading direction, and $W$ and $H$ are the quarter-cell measures of Eq.~\eqref{eq:cell_dimensions_main} (the factor $2$ recovers the full cell dimensions). Monotonic tests were run to a maximum engineering strain of $\epsilon_{\mathrm{eng}|y}=0.4$ to evaluate energy absorption, and cyclic tests were performed at several strain levels to quantify hysteretic dissipation, each on a fresh specimen.

The effective Poisson's ratio was obtained from image-based measurement of the central unit cell, chosen to minimize edge effects. Deformation was recorded with a digital camera and tracked in Tracker (open-source motion-analysis software); the axial and transverse strains were computed from the measured height and width changes of that cell, giving the effective in-plane Poisson's ratio $\nu_{yx}=-\epsilon_{\mathrm{eng}|x}/\epsilon_{\mathrm{eng}|y}$.

\section{Finite element modeling}
\label{sec:numerical_model}
Finite element (FE) simulations were performed using the Solid Mechanics module in COMSOL Multiphysics 6.4. This section describes the modeling assumptions, boundary conditions, and constitutive models used to simulate the quasi-static compression response of the lattice configurations.

\subsection{FE setup and boundary conditions}
\label{subsec:fe_setup}
The unit-cell geometries were created in SolidWorks and imported into COMSOL Multiphysics for quasi-static two-dimensional analyses. A stationary study with a plane-strain formulation ($\varepsilon_z=0$) was used, with geometric nonlinearity enabled. An out-of-plane thickness of $b=10~\mathrm{mm}$ was used to convert the reaction force per unit thickness into macroscopic stress. A single unit cell was modeled and taken to represent an infinite tessellation through antiperiodic boundary conditions applied to opposing boundary pairs. This unit-cell model provides the effective periodic response that the finite $4\times5$ experimental lattice is designed to approximate.

Consistent with the centrosymmetric deformation of the re-entrant mechanism, COMSOL's antiperiodicity condition (\(\vec{u}_{\mathrm{dst}}=-\vec{u}_{\mathrm{src}}\)) was used to impose opposite displacements on paired boundaries, which gives the relevant component relations
\begin{equation}
    u_{\mathrm{left}}=-u_{\mathrm{right}},
    \qquad
    v_{\mathrm{top}}=-v_{\mathrm{bottom}},
\end{equation}
where $u$ and $v$ denote the displacement components in the $x$- and $y$-directions, respectively. Uniaxial compression along $y$ was applied by prescribing the vertical displacement of the top boundary, and the corresponding reaction force was recorded. The macroscopic strain and stress were evaluated as
\begin{equation}
\epsilon_{\mathrm{eng}|y}
=
\frac{\left|v_{\mathrm{top}}-v_{\mathrm{bottom}}\right|}{2H},
\qquad
\sigma_{\mathrm{eng}|y}
=
\frac{\left|F_{\mathrm{top}}\right|}{2bW}.
\end{equation}
Here, $F_{\mathrm{top}}$ is the total reaction force over the top boundary of width $2W$, while $H$ and $W$ are the cell half-height and half-width, respectively, defined in Eq.~\eqref{eq:cell_dimensions_main}. These definitions are consistent with the homogenized quantities introduced in Section~\ref{sec:theory_frame}.

Contact between the frictional and re-entrant struts was represented using contact pairs with a penalty formulation. The normal and tangential penalty factors were controlled automatically by COMSOL, while the tangential response followed Coulomb friction with zero cohesion. The friction coefficient was not measured independently; instead, an effective value was calibrated by matching the periodic unit-cell
$\sigma_{\mathrm{eng}|y}$--$\epsilon_{\mathrm{eng}|y}$ response to the experimental FAC lattice response. This procedure gave $\mu=0.3$, which was subsequently used in the FAC apparent-modulus calculation and all FE simulations involving friction.

The unit cell was discretized using free quadrilateral elements. Mesh refinement was continued until the changes in both the predicted initial modulus and peak stress between successive meshes were less than $1\%$. The resulting mesh was then used for all simulations. Two sets of simulations were performed using the same geometry, mesh, boundary conditions, and solver settings. In the first set, used to validate the closed-form expressions in the elastic regime, plasticity was disabled and the struts were modeled as elastic, with the three-dimensional material inputs $E_0=2~\mathrm{GPa}$ and $\nu=0.33$. In the second set, used for comparison with the experimental monotonic response, plasticity was enabled using the elastoplastic constitutive model described in Section~\ref{subsec:elastoplastic_model}, with the same elastic constants. Geometric nonlinearity was retained in both sets. This choice is required by the frictional FAC models, in which contact and sliding demand a geometrically nonlinear formulation, and the same setting was applied to the AC and RAC models so that all three architectures are compared under identical solver settings.
\subsection{Elastoplastic model}
\label{subsec:elastoplastic_model}
For comparison with the experimental compression response, the Iron--PLA struts were modeled as elastoplastic using a von Mises yield criterion with isotropic hardening. Isotropic hardening was adopted because the simulations are monotonic, whereas the reverse-loading effects represented by kinematic hardening are mainly relevant to cyclic plasticity~\cite{Chaboche1986}. The yield function is
\begin{equation}
f=\sigma_{\mathrm{vM}}-\sigma_{\mathrm{ys}}\le0,
\end{equation}
where \(\sigma_{\mathrm{vM}}\) is the von Mises equivalent stress and \(\sigma_{\mathrm{ys}}\) is the current yield stress. The yield stress evolves with the equivalent plastic strain \(\epsilon_{\mathrm{ep}}\) as
\begin{equation}
\sigma_{\mathrm{ys}} = \sigma_{\mathrm{y0}} + \sigma_{\mathrm{h}}(\epsilon_{\mathrm{ep}}),
\label{eq:iso-hard}
\end{equation}
where \(\sigma_{\mathrm{y0}}\) is the initial yield stress and \(\sigma_{\mathrm{h}}\) is the hardening stress.

The hardening law was obtained from the uniaxial tensile tests described in Section~\ref{sec:exp_method}. The engineering stress--strain data were first converted to true measures,
\begin{equation}
\sigma_{\mathrm{true}}
=
\sigma_{\mathrm{eng}}(1+\epsilon_{\mathrm{eng}}),
\qquad
\epsilon_{\mathrm{true}}
=
\ln(1+\epsilon_{\mathrm{eng}}).
\end{equation}
The initial yield point was identified at
\(\epsilon_{\mathrm{y0}}=0.01\), giving
\(\sigma_{\mathrm{y0}}=19.42~\mathrm{MPa}\). Beyond yielding, the equivalent plastic strain and hardening stress were computed as
\begin{equation}
\epsilon_{\mathrm{ep}}
=
\epsilon_{\mathrm{true}}
-
\frac{\sigma_{\mathrm{true}}}{E_0},
\qquad
\sigma_{\mathrm{h}}
=
\sigma_{\mathrm{true}}
-
\sigma_{\mathrm{y0}}.
\end{equation}
The resulting tabulated relation \(\sigma_{\mathrm{h}}(\epsilon_{\mathrm{ep}})\) was supplied to COMSOL as the isotropic hardening law. The same response was assumed in tension and compression, and the model was taken to be rate-independent.

\subsection{Hyperelastic model}
The silicone matrix was modeled using a Mooney--Rivlin hyperelastic constitutive law. The material parameters were identified from the uniaxial compression experiments described in Section~\ref{sec:exp_method}.

For an incompressible material, the strain-energy density is
\begin{equation}
\Psi
=
C_{10}(I_1-3)
+
C_{01}(I_2-3),
\end{equation}
where \(I_1\) and \(I_2\) are the first and second invariants of the right Cauchy--Green deformation tensor. Under incompressible uniaxial deformation,
\[
\lambda_y=\lambda,
\qquad
\lambda_x=\lambda_z=\lambda^{-1/2},
\]
so the strain energy reduces to \(\Psi_{\mathrm{uni}}(\lambda)\). The corresponding first Piola--Kirchhoff (engineering) stress is
\[
P_{yy}
=
\frac{\mathrm d\Psi_{\mathrm{uni}}}{\mathrm d\lambda}
=
2\left(
C_{10}
+
\frac{C_{01}}{\lambda}
\right)
\left(
\lambda-\lambda^{-2}
\right).
\]
Fitting this relation to the experimental response yielded
\[
C_{10}=0.11~\mathrm{MPa},
\qquad
C_{01}=-0.032~\mathrm{MPa}.
\]

Although the parameters were identified using the incompressible formulation, the finite element model employed a nearly incompressible Mooney--Rivlin material by introducing a volumetric penalty with a bulk-to-shear modulus ratio \(K/G\approx1000\). This permits small volumetric changes for numerical stability while preserving the nearly incompressible behavior of the silicone. Under plane-strain compression, the resulting hydrostatic pressure field produces the matrix-confinement effect discussed in Section~\ref{sec:design_strat}.

\section{Results and discussion}
\label{sec:result}
This section presents the mechanical response of the proposed configurations and evaluates the friction-based and incompressibility-based enhancement mechanisms. The analysis builds from validation toward design guidance: the closed-form model is first checked against simulation and experiment, the monotonic and cyclic behavior then establishes how each mechanism contributes to load-carrying capacity, plateau stability, energy absorption, and dissipation, and a parametric study finally identifies the geometric conditions under which the friction mechanism remains effective. The section is organized into five parts: (i) validation of the analytical model in the elastic regime; (ii) monotonic loading of unfilled and tailored-filled lattices; (iii) cyclic loading and energy dissipation; (iv) a parametric study of the frictional strut; and (v) a synthesis with the resulting design implications.
\subsection{Validation of the analytical model (elastic regime)}
\label{subsec:result_valanaly}
Before using the closed-form expressions of Section~\ref{sec:theory_frame} as a design tool, their accuracy is established against elastic FE simulations and experiments. Agreement here supports the use of the closed-form expressions to estimate the effective stiffness and Poisson's ratio directly from geometry, reducing the need for separate simulations during preliminary design. The reference geometry of Section~\ref{sec:design_strat} is used ($\bar{t}\approx0.096$, $\bar{l}_f\approx0.509$, $\varphi_f=0.500$, $\bar{l}_r\approx0.636$, $\varphi_r=0.625$); the FAC apparent modulus is evaluated with friction coefficient $\mu=0.3$. For consistency with the plane-strain FE formulation, the analytical moduli are dimensionalized using $E_{\mathrm{ps}}=2.244~\mathrm{GPa}$ from Eq.~\eqref{eq:plane_strain_beam_modulus}. The validation simulations use linear-elastic struts together with the solver settings described in Section~\ref{subsec:fe_setup}, geometric nonlinearity being retained for all three architectures. The closed-form expressions are, in contrast, linearized about the reference configuration and are strain independent, whereas the effective properties of re-entrant cells evolve with strain through the changing re-entrant angle, an effect that originates in the cell kinematics rather than in the constituent material~\cite{Wan2004,Fu2016}. All comparisons are accordingly made at small compressive strain, and the differences reported below include the contribution of this evolving geometry.

\subsubsection{Poisson's ratio validation}

\begin{figure}[H]
\centering
\includegraphics[width=0.98\linewidth]{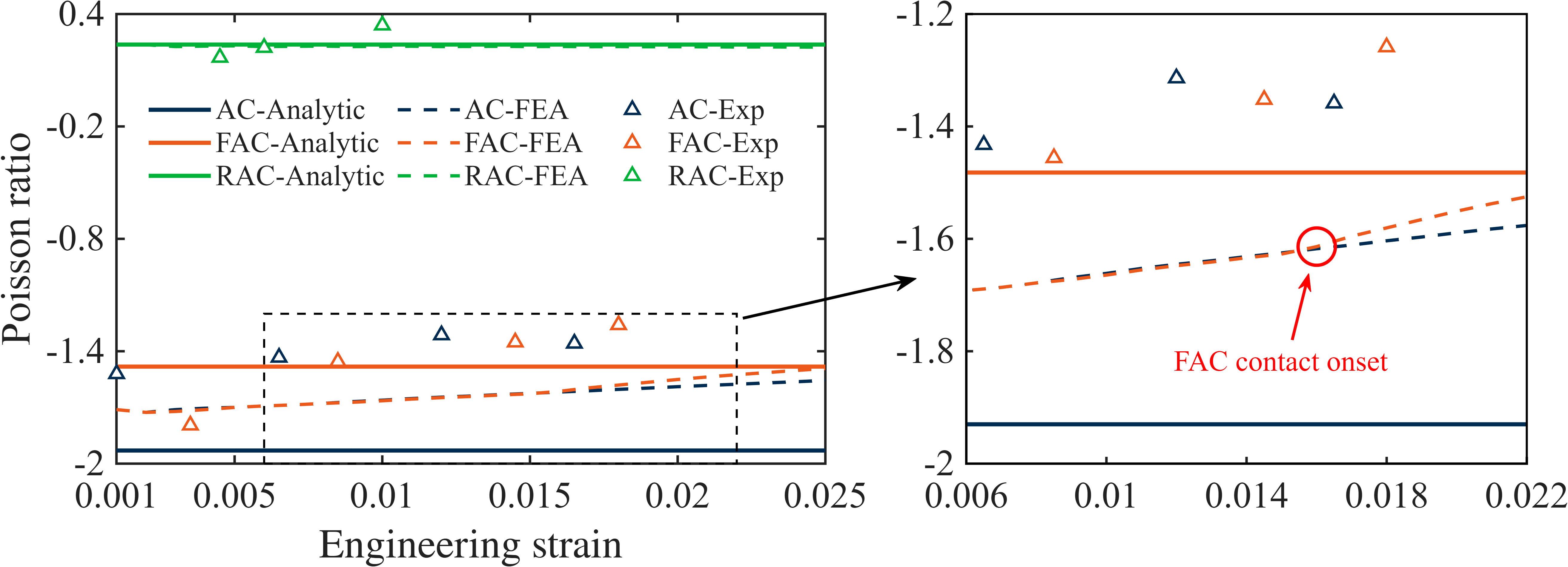}
\caption{Comparison of the effective in-plane Poisson's ratio ($\nu_{yx}$) predicted analytically and obtained from FE simulations and experiments for the AC, FAC, and RAC unit cells. The analytical values are linearized estimates evaluated at the reference configuration and are shown as strain-independent. The dashed box identifies the region enlarged in the right panel. The zoomed view highlights the contact onset predicted by the FE model; beyond this point, the FAC response deviates slightly from that of AC owing to contact-induced elastic load sharing. }
\label{fig:nu-ana-fea}
\end{figure}

Fig.~\ref{fig:nu-ana-fea} compares the analytical, FE, and experimental effective Poisson's ratios of the AC, FAC, and RAC lattices under small compressive strains for the reference geometry ($\theta = 17^\circ$). Overall, the analytical predictions agree well with both the FE simulations and the experiments, confirming that the proposed kinematic models capture the dominant deformation mechanisms governing the lateral response of all three architectures.

Small differences remain between the analytical and FE predictions because the closed-form model assumes ideal beam kinematics, whereas the FE model also captures joint compliance, transverse shear, and finite strut thickness. These effects become increasingly important as the relative thickness $\bar t$ increases, where the joints rotate less freely and part of the deformation is transferred to shear and local stretching~\cite{Gibson1982,Masters1996,Whitty2002}. Consequently, the analytical solution slightly overestimates the magnitude of the negative Poisson's ratio. This interpretation is supported by additional FE simulations, which show that the analytical prediction for the AC lattice is recovered almost exactly when $\bar t\le0.01$.

The three architectures exhibit distinct lateral deformation mechanisms. The AC lattice retains the largest negative Poisson's ratio because its deformation is governed entirely by re-entrant bending. Before contact occurs, the FAC lattice follows essentially the same response, indicating that the added strut introduces negligible kinematic constraint during the initial stage of compression. After the frictional strut comes into contact with the re-entrant member (Fig.~\ref{fig:nu-ana-fea}, zoomed view), the FE solution shows only a slight deviation from the AC response, demonstrating that contact-induced elastic load sharing has only a limited influence on the auxetic deformation itself. In contrast, the RAC lattice exhibits a positive Poisson's ratio because the bonded reinforcement suppresses the re-entrant bending mechanism, leaving the lateral deformation to be governed primarily by axial stretching of the reinforced struts.

Two additional observations can be made from Fig.~\ref{fig:nu-ana-fea}. First, the magnitude of $\nu_{yx}$ decreases slightly with increasing compressive strain owing to geometric nonlinearity, as the evolving re-entrant angle modifies the cell kinematics, in agreement with large-deflection analyses of re-entrant honeycombs~\cite{Wan2004}. Second, although contact reduces the magnitude of the negative Poisson's ratio, FAC remains strongly auxetic. The sliding design enables stiffness and dissipation enhancements while largely preserving the desirable auxetic response.

\subsubsection{Effective Young's modulus validation}
\label{subsec:result_modulus_validation}

The Poisson's-ratio comparison confirms that FAC largely preserves the auxetic kinematics of AC, whereas RAC suppresses the re-entrant bending mechanism. Table~\ref{tab:compare_ana_fea} compares the corresponding effective Young's moduli predicted by the closed-form model with the elastic FE results for the reference geometry.

\begin{table}[H]
\centering
\caption{Analytical and FE effective moduli of AC, FAC, and RAC, including the apparent FAC modulus at $\mu=0.3$. Each modulus is the slope of the straight line joining the two end points of a stated strain interval: $\epsilon_{\mathrm{eng}|y}=0$ to $0.01$ for AC and RAC, and $\epsilon_{\mathrm{eng}|y}=0.03$ to $0.04$ for FAC, the latter chosen to lie after contact is established. FE settings are those of Section~\ref{subsec:fe_setup}. The RAC analytical value is a leading-order stretching-dominated estimate. All values are in MPa and the relative difference is $\left|\mathrm{FE}-\mathrm{Analytical}\right|/\mathrm{FE}\times100\%$.}
\label{tab:compare_ana_fea}
\begin{tabular}{@{}lcccc@{}}
\toprule
Method
& $E_{y,\mathrm{eff}}^{\mathrm{AC}}$
& $E_{y,\mathrm{eff}}^{\mathrm{FAC}}$ $(\mu=0)$
& $E_{y,\mathrm{app}}^{\mathrm{FAC}}$ $(\mu=0.3)$
& $E_{y,\mathrm{eff}}^{\mathrm{RAC}}$ \\
\midrule
Analytical               & 12.34 & 21.15 & 25.92 & 253.24 \\
FE                       & 12.65 & 18.85 & 22.59 & 207.73 \\
\addlinespace
\begin{tabular}[c]{@{}l@{}}
Relative\\
difference (\%)
\end{tabular}& 2.45  & 12.20 & 14.74 & 21.91  \\
\bottomrule
\end{tabular}
\end{table}

The stiffness progression follows the mechanism hierarchy established in Section~\ref{sec:theory_frame}. AC is bending dominated and provides the lowest stiffness. Once contact is established, the added FAC members form a second elastic load path that raises the recoverable modulus even without friction; this increase is structural and precedes the additional frictional contribution predicted by Eq.~\eqref{eq:Ey_FAC_app} at $\mu=0.3$. The plane-strain-corrected AC estimate agrees closely with the FE result, whereas the FAC expressions overpredict it, reflecting the scalar parallel-branch approximation and the simplified representation of contact-induced load transfer and sliding. As noted at the start of this section, the differences in Table~\ref{tab:compare_ana_fea} also contain the contribution of the evolving cell geometry, which the linearized expressions do not represent. The model nonetheless reproduces the stiffness ordering of the three architectures and captures the enhancement produced by elastic load sharing and frictional resistance.

The experimental FAC modulus of approximately $21.5~\mathrm{MPa}$ lies within the range of the analytical and FE post-contact predictions, while the experimental AC modulus of approximately $13.5~\mathrm{MPa}$ also agrees reasonably well with both estimates. For RAC, the leading-order analytical model captures the large stiffness increase associated with the bonded axial load path but exceeds the periodic FE result. This is consistent with the simplified kinematics of Eq.~\eqref{eq:Ey_RAC_nondim_equal}: coupled bending, rotational restraint at the bonded intersections, and deformation of the horizontal members all introduce additional compliance in the FE model but are omitted from the closed-form estimate. Both idealized predictions exceed the experimental RAC modulus of approximately $100~\mathrm{MPa}$ by roughly a factor of two, demonstrating the sensitivity of the bonded architecture to printed-joint quality and specimen-scale instability. Macroscopic inspection revealed reduced joint definition, local bead discontinuity, and imperfect fusion near the reinforcement--re-entrant strut intersections. Similar experimental--numerical deviations, together with failure at rigid wall junctions, were reported for 3D-printed PLA stiffened re-entrant cells by \"{O}zt\"{u}rk et al.~\cite{Ozturk2022}. The analytical and FE RAC results represent the stiffness of an idealized, defect-free bonded architecture.

Taken together, these results show why stiffness alone is insufficient for evaluating energy-absorbing performance. RAC maximizes the initial modulus by suppressing the compliant deformation mechanism, whereas FAC produces a more moderate stiffness increase while retaining the auxetic collapse mode and introducing frictional dissipation. The remainder of this section considers the usable crushing stroke, post-peak stability, and energy absorption in addition to the initial stiffness.

\subsection{Monotonic loading}
\label{subsec:result_monotonic}

This subsection examines how friction and tailored matrix confinement reshape the monotonic compressive response of the re-entrant lattices. The $\sigma_{\mathrm{eng}|y}$--$\epsilon_{\mathrm{eng}|y}$ curves are obtained from the measured $F$--$\delta$ data using the definitions in Section~\ref{subsec:exp_phytest}. Fig.~\ref{fig:unfill-fill} summarizes the response. Panels~(a) and~(b) compare the experimental curves with elastoplastic FE predictions for the unfilled and tailored-filled lattices over the small-strain regime, while panel~(c) compares all experimental responses over the full compression stroke. The three architectures represent distinct load-transfer mechanisms: AC is bending dominated, FAC combines re-entrant bending with contact-induced elastic load sharing and frictional resistance, and RAC is governed by bonded reinforcement and axial stretching.

The FE curves in Fig.~\ref{fig:unfill-fill}(a,b) are used primarily to identify the deformation mechanisms and compare the initial loading response. The model represents a single periodic unit cell, so it captures the ideal periodic deformation of each architecture, but is not intended to reproduce specimen-scale effects such as free-edge deformation, long-wavelength buckling, progressive localization, and fracture across the finite lattice. Capturing the full post-peak collapse at large strain would require a multi-cell or full-lattice model, as commonly used in detailed crushing simulations of honeycomb and auxetic lattices~\cite{HongyongJiang2020, ChangQi2020, Jimenez2013}. The unit-cell model is used here as a computationally efficient tool for extracting the governing mechanisms and effective properties, while the full-stroke post-peak response and energy absorption are evaluated experimentally in Fig.~\ref{fig:unfill-fill}(c).

\subsubsection{Unfilled lattices}
\label{subsec:result_mech_resp_unfill}

\begin{figure}[H]
\centering
\includegraphics[width=1\linewidth]{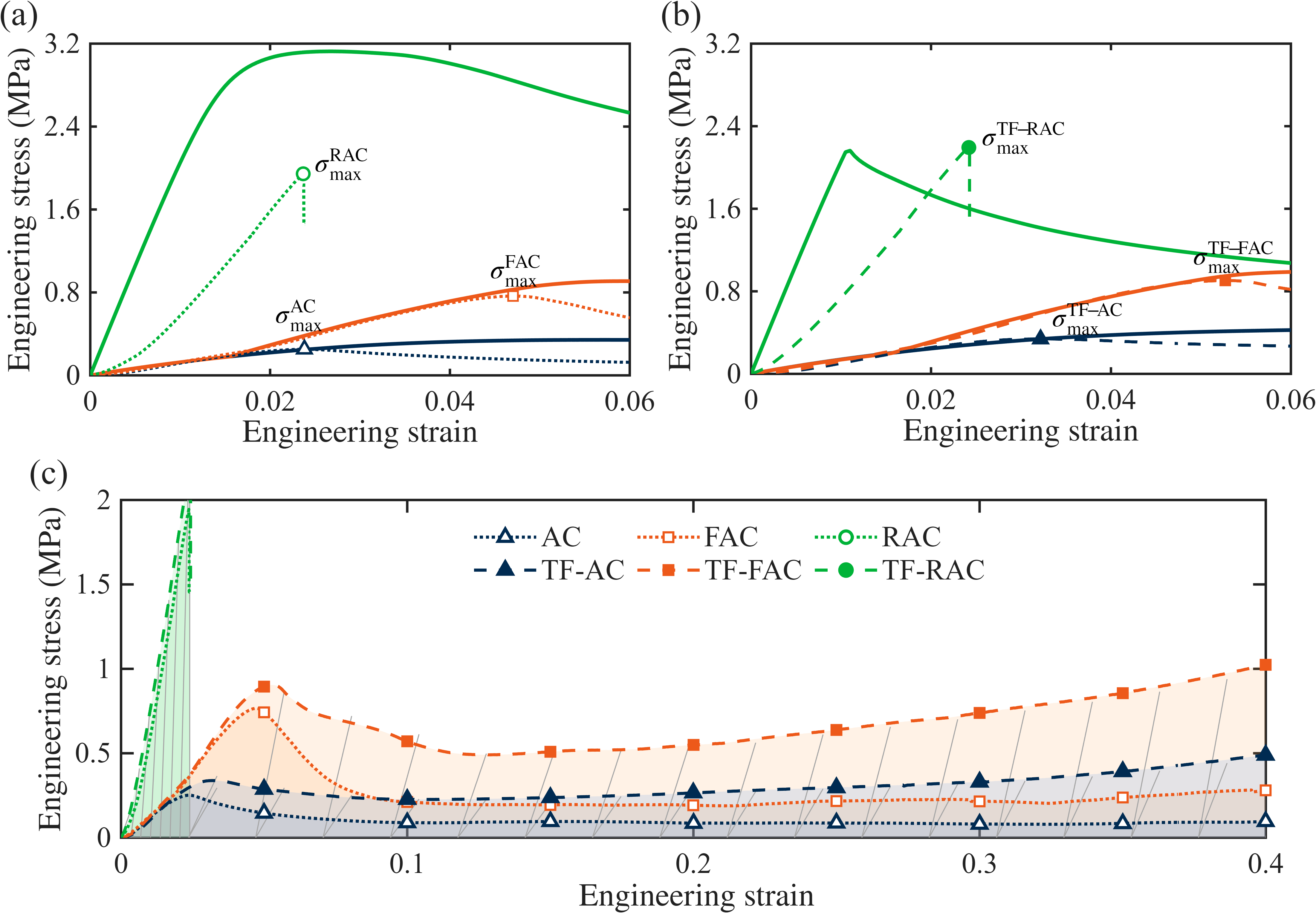}
\caption{Engineering stress--strain responses under quasi-static compression. (a) Unfilled AC, FAC, and RAC lattices, with finite element predictions shown by solid lines and experimental results by dotted lines. (b) Tailored-filled TF-AC, TF-FAC, and TF-RAC lattices, with finite element predictions shown by solid lines and experimental results by dashed lines. (c) Experimental responses over the full compression stroke. Triangles, squares, and circles denote AC-, FAC-, and RAC-type lattices, respectively, while dotted and dashed lines denote unfilled and tailored-filled configurations. The gray hatched regions indicate the additional stress sustained by each tailored-filled lattice relative to its corresponding unfilled counterpart.}
\label{fig:unfill-fill}
\end{figure}

\begin{figure}[H]
\centering
\includegraphics[width=0.95\linewidth]{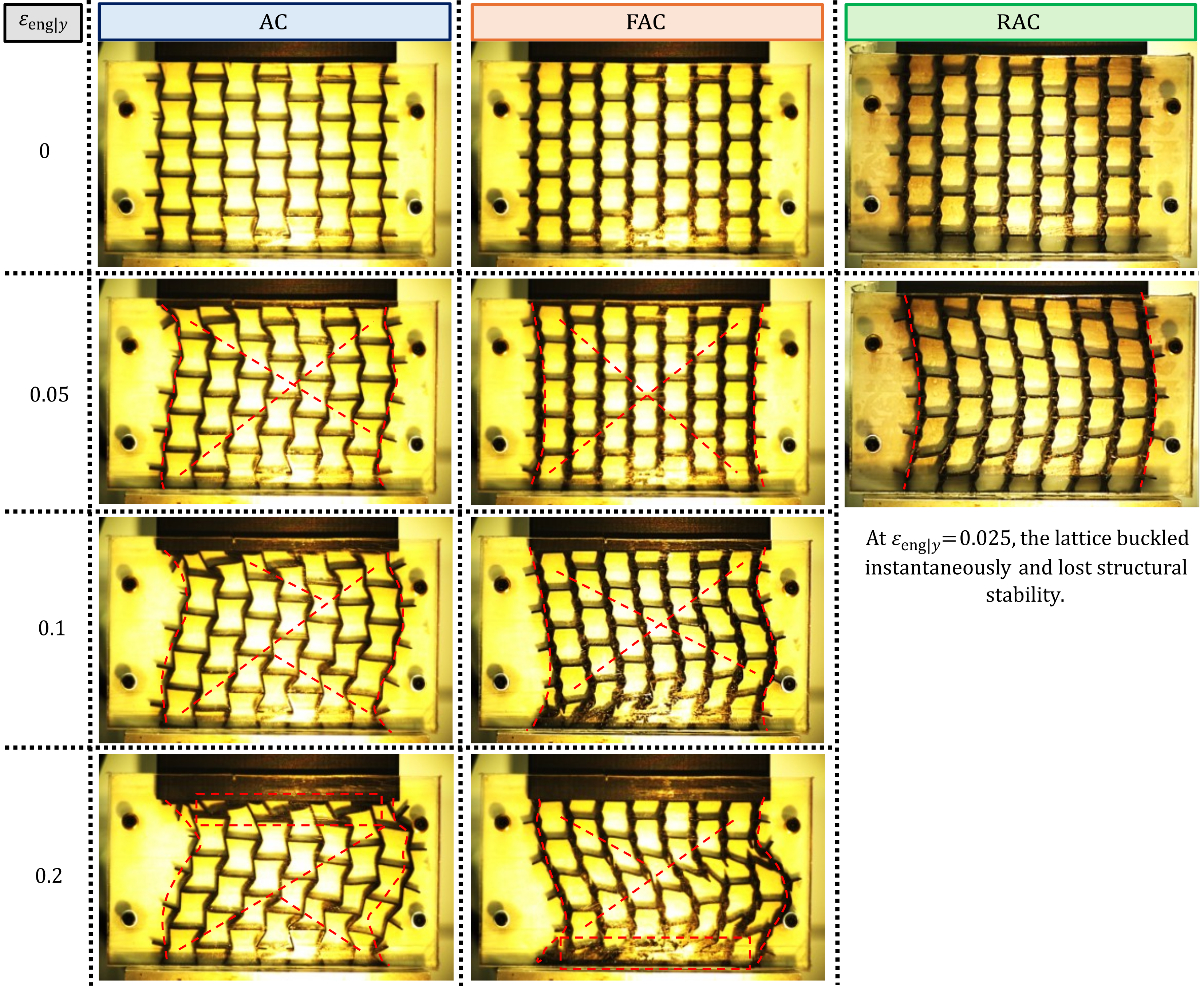}
\caption{Deformation modes of unfilled lattices under quasi-static compression. AC and FAC deform through progressive X-shaped shear bands, while RAC undergoes premature buckling and loses structural stability at small strain. Red dashed lines guide the eye toward the dominant deformation bands.}
\label{fig:def-mode-unfill}
\end{figure}

Fig.~\ref{fig:unfill-fill}(a) shows that the unfilled AC, FAC, and RAC lattices all rise to a peak stress, $\sigma_{\max}$, followed by softening, but their post-peak responses differ substantially because each architecture activates a different deformation mode. Here, $\sigma_{\max}$ denotes the first local peak preceding the post-peak softening or instability regime. The AC lattice provides the bending-dominated baseline. It reaches the lowest peak stress among the unfilled configurations, $\sigma_{\max}^{\mathrm{AC}}\approx0.25~\mathrm{MPa}$, and then softens gradually, indicating progressive collapse rather than catastrophic failure. The deformation images in Fig.~\ref{fig:def-mode-unfill} show that AC folds through a stable X-shaped shear band that develops smoothly with increasing compression. Similar X-shaped deformation bands have been reported in re-entrant auxetic honeycombs under quasi-static crushing and are associated with diagonal localization of cell rotation, lateral contraction, and progressive auxetic collapse~\cite{HongyongJiang2020,ChangQi2020,OuyangShangbin2025}. This mode provides a long deformation stroke, but the stress level remains low.

Introducing the frictional strut changes the response without destroying the auxetic collapse mode. Once contact is established between the frictional and re-entrant struts, the FAC lattice gains an additional load path and frictional resistance. This raises the peak stress to nearly three times that of AC, $\sigma_{\max}^{\mathrm{FAC}}\approx3\sigma_{\max}^{\mathrm{AC}}$, and shifts the peak to approximately twice the strain reached by AC. The delayed peak indicates that FAC can sustain increasing load over a larger pre-peak deformation range before softening begins. Such a combination of higher peak stress and larger usable stroke is desirable for large-deformation applications. As in AC, the deformation remains governed by an X-shaped shear-band pattern, showing that elastic load sharing and frictional resistance strengthen the lattice while preserving the progressive bending-dominated collapse mechanism. Instead of collapsing immediately after peak loading, FAC continues to carry load beyond $\sigma_{\max}^{\mathrm{FAC}}$ over a larger deformation range, as seen in Fig.~\ref{fig:unfill-fill}(c).

The RAC lattice shows what happens when the added strut is bonded instead of being allowed to slide. Bonding the added strut suppresses sliding and activates direct axial load transfer, producing the highest initial stiffness and the largest peak stress among the unfilled lattices, with $\sigma_{\max}^{\mathrm{RAC}}\approx8\sigma_{\max}^{\mathrm{AC}}$. This large increase in peak stress comes at the cost of deformation tolerance. The bonded reinforcement prevents the lattice from reorganizing into a stable X-shaped shear band; instead, the specimen buckles almost instantaneously once the critical load is reached and the stress collapses. The deformation sequence in Fig.~\ref{fig:def-mode-unfill} confirms this abrupt loss of stability: the peak at $\epsilon_{\mathrm{eng}|y}=0.023$ (Table~\ref{tab:summary_all_result}) is followed almost immediately by buckling at $\epsilon_{\mathrm{eng}|y}\approx0.025$, leaving no interval in which a sustained post-peak collapse mode can develop.

The RAC results also clarify why the FE--experiment discrepancy in peak stress is much larger for this architecture than for AC and FAC. The initial-slope difference has already been discussed in Section~\ref{subsec:result_modulus_validation} and is mainly associated with the sensitivity of the bonded reinforcement path to printed-joint quality. The peak-stress difference has a different origin. The single periodic unit-cell model cannot represent the specimen-scale buckling mode observed experimentally; such modes require a larger finite-lattice model or a wavelength-based stability analysis~\cite{Jimenez2013}. As a result, the reinforced cell is forced to continue deforming through an idealized periodic crushing path, which requires a higher load and leads to an overprediction of $\sigma_{\max}^{\mathrm{RAC}}$. In the experiment, the finite lattice has free lateral boundaries and small geometric imperfections; once the critical load is reached, the specimen can buckle globally and lose stability, giving a much lower measured peak stress.

The unfilled responses define the first design trade-off. AC provides stable but low-stress progressive collapse; FAC preserves this stable collapse mechanism while substantially increasing the load-carrying capacity through frictional contact; RAC achieves the highest stiffness and peak stress, but loses deformation tolerance and fails prematurely through buckling.

\subsubsection{Effect of tailored matrix filling}
\label{subsec:result_mech_resp_fill}

\begin{figure}[H]
\centering
\includegraphics[width=0.99\linewidth]{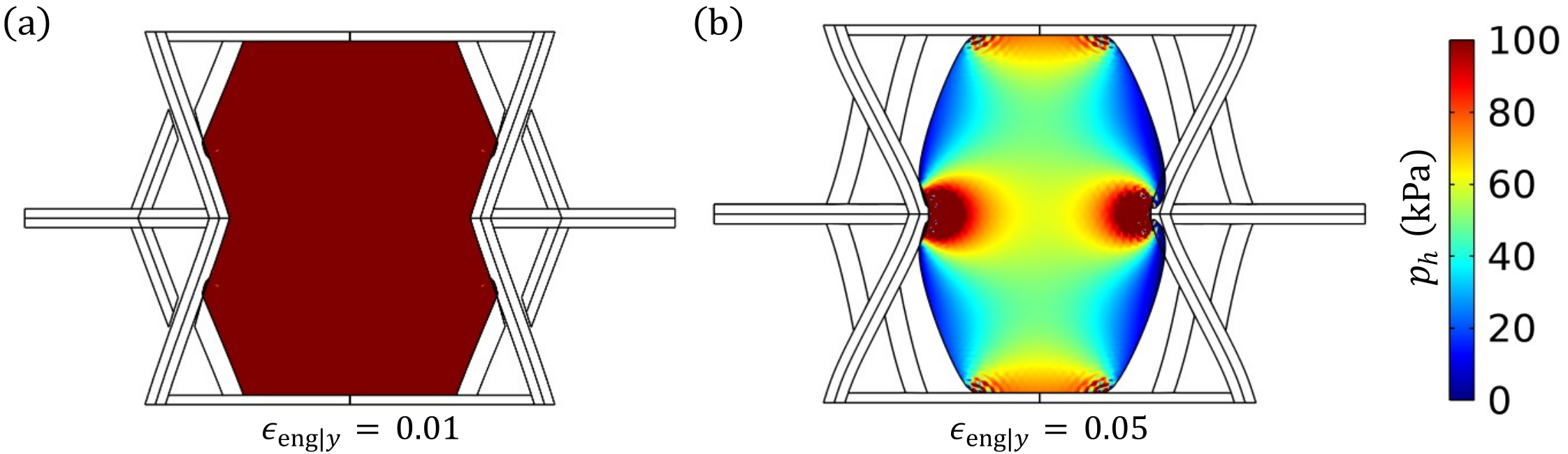}
\caption{Compressive hydrostatic pressure $p_h$ in the rubber matrix: (a) fully filled FAC at $\epsilon_{\mathrm{eng}|y}=0.01$, showing early locking, and (b) TF-FAC at $\epsilon_{\mathrm{eng}|y}=0.05$, with the sliding clearance preserved. Both panels use a $0$--$100~\mathrm{kPa}$ scale and represent different deformation states.}
\label{fig:full-tailored-fac}
\end{figure}

The unfilled AC and FAC lattices share a low post-peak plateau, whereas RAC loses stability before a sustained collapse response can develop. Both behaviors limit the energy absorbed over the remaining compression stroke. A soft polymer matrix can improve the response by occupying the open cell space and carrying load as the struts close during compression. Its placement, however, is crucial. A preliminary unit-cell screening compared fully filled and tailored-filled cells. As shown in Fig.~\ref{fig:full-tailored-fac}(a), full filling increases confinement and stiffness, but in FAC it also restricts the sliding clearance and can lock the frictional interface. Tailored filling was selected to keep the region surrounding the sliding contact free of matrix while retaining the matrix within the remaining cell interior. This arrangement preserves the FAC sliding pathway while introducing incompressibility-driven confinement.

Fig.~\ref{fig:full-tailored-fac} shows why the matrix distribution, rather than the matrix volume alone, controls the FAC response. In the fully filled FAC, the matrix surrounding the frictional members becomes
hydrostatically constrained at only $\epsilon_{\mathrm{eng}|y}=0.01$ and obstructs the relative motion
required for sliding, causing premature locking. In TF-FAC, withholding the matrix from the contact region preserves the sliding clearance up to $\epsilon_{\mathrm{eng}|y}=0.05$. The retained matrix still develops hydrostatic pressure within the confined cell interior and contributes to load support without arresting the frictional mechanism. Because the panels represent different deformation states, the pressure fields are used to demonstrate the location and persistence of confinement rather than to compare their magnitudes directly.

\begin{figure}[H]
\centering
\includegraphics[width=0.95\linewidth]{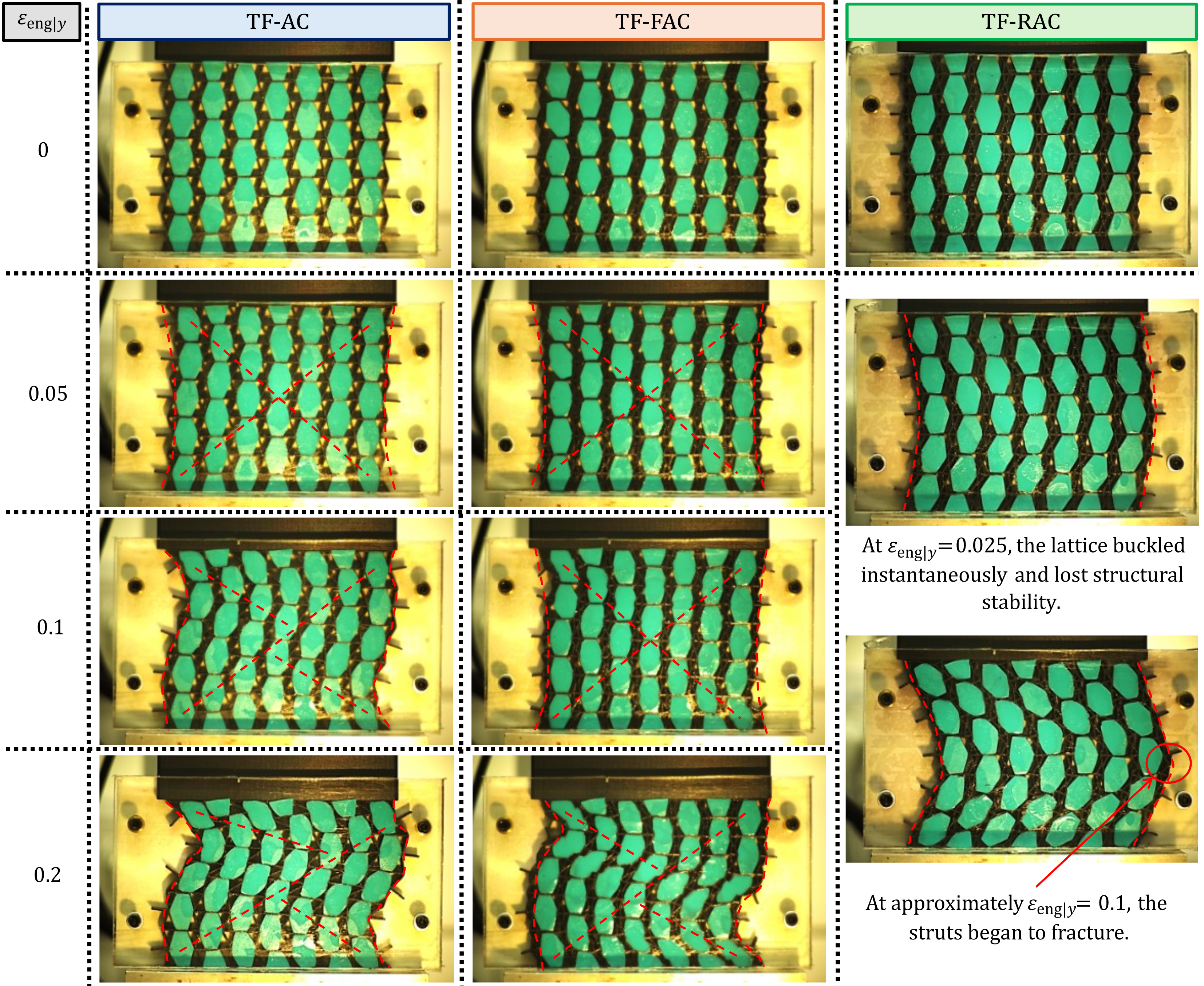}
\caption{Deformation modes of the tailored-filled lattices under quasi-static compression. TF-AC and TF-FAC retain the progressive X-shaped shear-band mode, whereas TF-RAC undergoes early instability despite matrix confinement.}
\label{fig:def-mode-fill}
\end{figure}

For TF-AC and TF-FAC, tailored filling changes the response mainly after the peak. The peak stress increases only moderately because the matrix is soft, whereas the post-peak response becomes substantially more stable. This effect is clearest in Fig.~\ref{fig:unfill-fill}(c): TF-AC and TF-FAC retain substantially higher stresses over the full stroke than their unfilled counterparts. The deformation images in Fig.~\ref{fig:def-mode-fill} show that both architectures retain the X-shaped shear-band mode. The lattice struts continue to govern the deformation pattern, while the matrix confined within the closing cell cavities sustains the post-peak load.

TF-FAC combines contact-induced load sharing, frictional sliding, and matrix confinement. Elastic load sharing through the frictional branch raises the load-carrying capacity, frictional sliding provides dissipation, and the tailored matrix prevents the post-peak stress from falling to the low plateau observed in unfilled FAC. Through these combined mechanisms, TF-FAC maintains a high stress over the longest useful stroke among the tested configurations. TF-RAC, in contrast, demonstrates the limitation of applying tailored confinement to a reinforcement-dominated architecture. Although it reaches a high peak stress, the bonded reinforcement promotes early instability and prevents the cell from exploiting the confinement mechanism over a sustained collapse stroke. Once premature buckling governs the deformation, the matrix cannot recover the progressive collapse mode.

\subsubsection{Energy absorption and crushing efficiency}
\label{subsec:result_monotonic_energy}

\begin{figure}[H]
\centering
\includegraphics[width=0.99\linewidth]{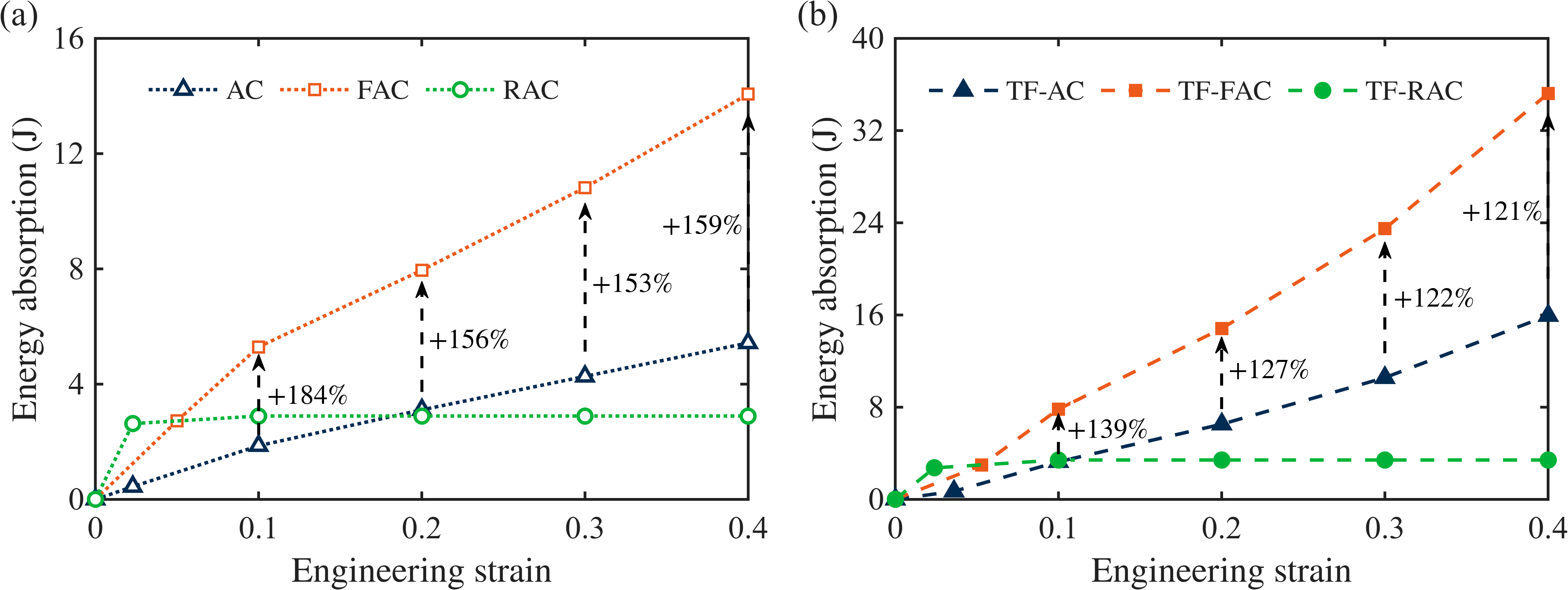}
\caption{Energy absorption as a function of compressive strain for (a) unfilled lattices (AC, FAC, and RAC) and (b) tailored-filled lattices (TF-AC, TF-FAC, and TF-RAC). The percentage annotations indicate the increase in energy absorption relative to the corresponding auxetic baseline in each panel, namely AC in (a) and TF-AC in (b). Testing of RAC and TF-RAC was terminated after loss of structural
stability at their respective final measured strains. Their
energy-absorption curves are held constant beyond those strains solely
for visual comparison and do not indicate further energy absorption.}
\label{fig:EA-strain-ac-fac-rac}
\end{figure}

The energy absorption up to a compressive displacement $\delta$ is evaluated directly from the measured $F$--$\delta$ response as
\begin{equation}
EA(\delta)
=
\int_{0}^{\delta}
F\,\mathrm{d}\delta .
\label{eq:EA_monotonic}
\end{equation}
The resulting energy is reported as a function of the corresponding engineering strain $\epsilon_{\mathrm{eng}|y}$ to compare different specimens over the same compression range. Because the useful strain limit depends on the application, $EA$ is evaluated over the full strain range in Fig.~\ref{fig:EA-strain-ac-fac-rac}.

The energy trends follow directly from the deformation mechanisms discussed above. For the unfilled lattices, RAC absorbs energy rapidly at very small strain because of its high peak stress, but the measured energy accumulation terminates once buckling causes loss of structural stability. AC absorbs energy more gradually but remains limited by its low stress level. FAC gives the best unfilled response because it combines a higher stress level with a longer usable stroke. At $\epsilon_{\mathrm{eng}|y}=0.4$, it reaches $EA_{0.4}=14.0~\mathrm{J}$, compared with $5.4~\mathrm{J}$ for AC, corresponding to a $159\%$ increase. Tailored filling produces a larger gain by preventing the post-peak stress from collapsing. TF-AC and TF-FAC absorb substantially more energy than their unfilled counterparts, while the measured TF-RAC response again terminates early because the reinforced architecture loses stability at small strain. At the same strain, TF-FAC reaches $EA_{0.4}=35.2~\mathrm{J}$, representing increases of approximately $121\%$ over TF-AC and $552\%$ over unfilled AC. These results show that friction-enabled contact and matrix confinement are most effective when combined in the tailored-filled FAC architecture.

The stability of the post-peak response is further quantified using the crushing efficiency,
\begin{equation}
\eta
=
\frac{\sigma_{\mathrm{mean}}}{\sigma_{\max}}\times100\%,
\qquad
\sigma_{\mathrm{mean}}
=
\frac{
\int_{0}^{\epsilon_{\mathrm{eng}|y}}
\sigma_{\mathrm{eng}|y}\,\mathrm{d}\epsilon_{\mathrm{eng}|y}
}
{\epsilon_{\mathrm{eng}|y}}.
\label{eq:crush_eff}
\end{equation}
Here, $\sigma_{\mathrm{mean}}$ measures the average stress sustained over the compression stroke, while $\eta$ compares this average stress with the peak stress. The unfilled AC and FAC lattices exhibit low crushing efficiencies because much of the stroke occurs at stresses far below their peak values. Tailored filling raises the mean stress and substantially improves the efficiency: at $\epsilon_{\mathrm{eng}|y}=0.4$, $\eta$ reaches approximately $89\%$ for TF-AC and $72\%$ for TF-FAC. Although TF-FAC has a lower crushing efficiency than TF-AC, this difference reflects its larger peak stress rather than lower energy absorption. TF-FAC sustains a higher mean stress and absorbs the most total energy among all tested lattices. The remaining difference between its mean and peak stresses also identifies scope for improving the tailored-fill design. The present matrix layout was selected to preserve the FAC sliding pathway while introducing confinement, rather than through an optimization procedure. Further optimization of the matrix placement could reduce the peak-to-plateau drop and bring $\sigma_{\mathrm{mean}}$ closer to $\sigma_{\max}$.

The improvement obtained by adding the matrix must be balanced against the added mass. The matrix increases the absolute energy absorption, mean crushing stress, and crushing efficiency, but it also increases the specimen mass. When $EA_{0.4}$ is normalized by the measured specimen mass, unfilled FAC retains the highest specific energy absorption, whereas TF-FAC provides the highest absolute energy absorption and sustained post-peak stress. The preferred architecture depends on the governing design constraint: unfilled FAC is favorable when mass-normalized performance governs, whereas TF-FAC is favorable when absolute energy absorption, crushing stability, and sustained load govern.


\subsection{Cyclic loading}
\label{subsec:result_cyclic}

The monotonic tests quantify the total energy absorbed during a single compression stroke, whereas the cyclic tests identify whether the energy-dissipation mechanism can operate repeatedly. This distinction is important for reusable absorbers. Under cyclic loading, energy can be dissipated either through damage-based mechanisms or through repeatable mechanisms. Plastic yielding and fracture can dissipate large amounts of energy, but they are generally associated with permanent deformation and reduced reusability~\cite{DongwuLi2026,YLChen2025}. In cyclic architected materials, such damage accumulation is often reflected by cyclic softening, residual-strain accumulation, and a gradual reduction in load-bearing capacity or dissipated energy with repeated cycles~\cite{Schneider2026}. For reusable absorbers, a more desirable route is to dissipate energy through interfacial friction while storing enough elastic energy in the surrounding lattice to reopen the contact and recover the original shape after unloading. This principle has been used in friction-based mechanical metamaterials, where internal sliding contacts create a loading--unloading offset and the elastic frame provides shape recovery~\cite{Garland2020,Patil2023,DongwuLi2026,Patil2026}.

\begin{figure}[H]
\centering
\includegraphics[width=0.99\linewidth]{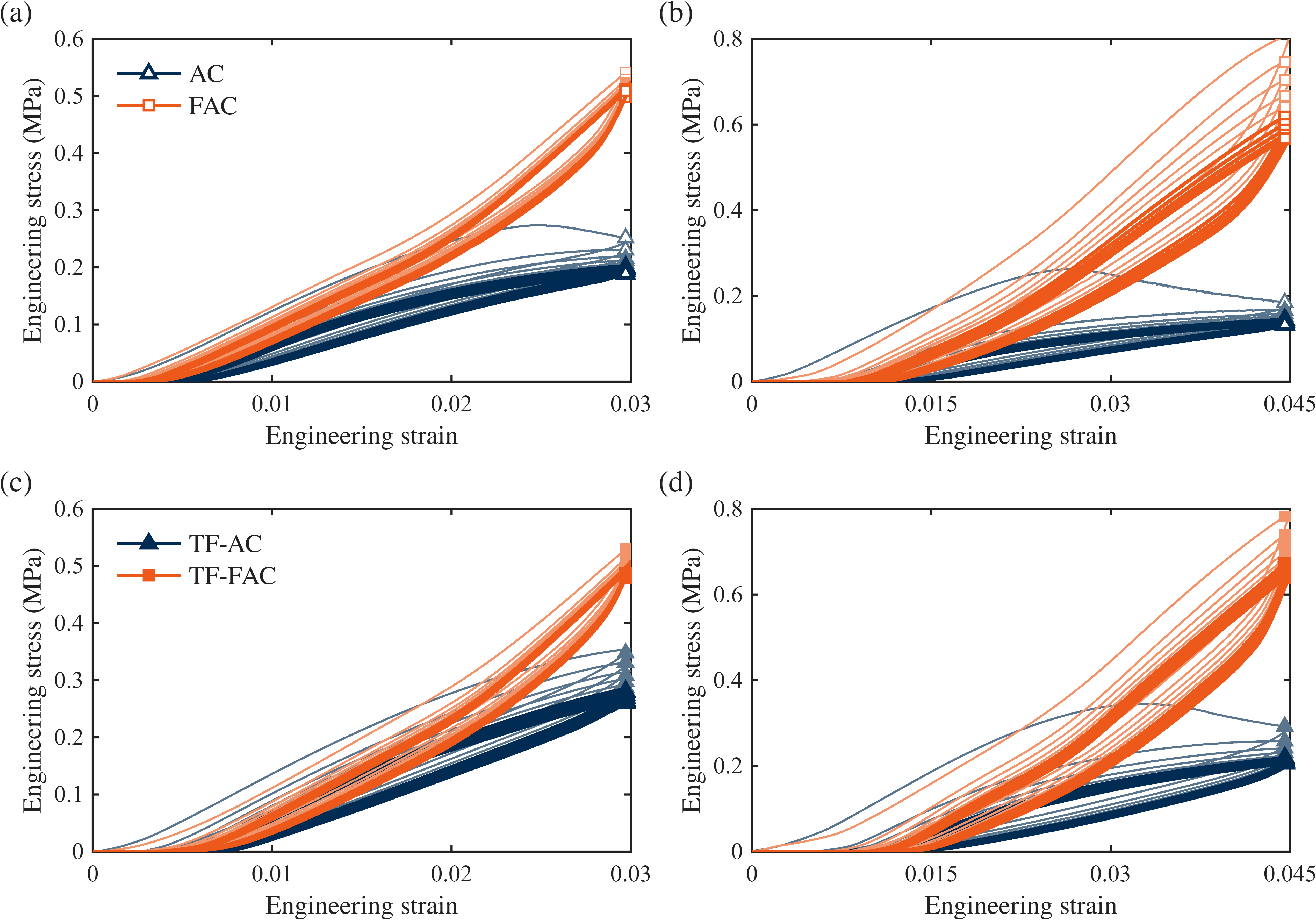}
\caption{Cyclic compression loading--unloading loops for all ten cycles. (a,b) AC and FAC lattices at maximum strains of $\epsilon_{\mathrm{eng}|y}=0.03$ and $0.045$, respectively. (c,d) TF-AC and TF-FAC lattices at maximum strains of $\epsilon_{\mathrm{eng}|y}=0.03$ and $0.045$, respectively. Within each panel, successive cycles progress from lighter to darker shades of the corresponding configuration color; cycles 1--5 are shown in lighter shades and cycles 6--10 in darker shades.}
\label{fig:cyclic_dissipation_loops}
\end{figure}

\begin{figure}[H]
\centering
\includegraphics[width=0.99\linewidth]{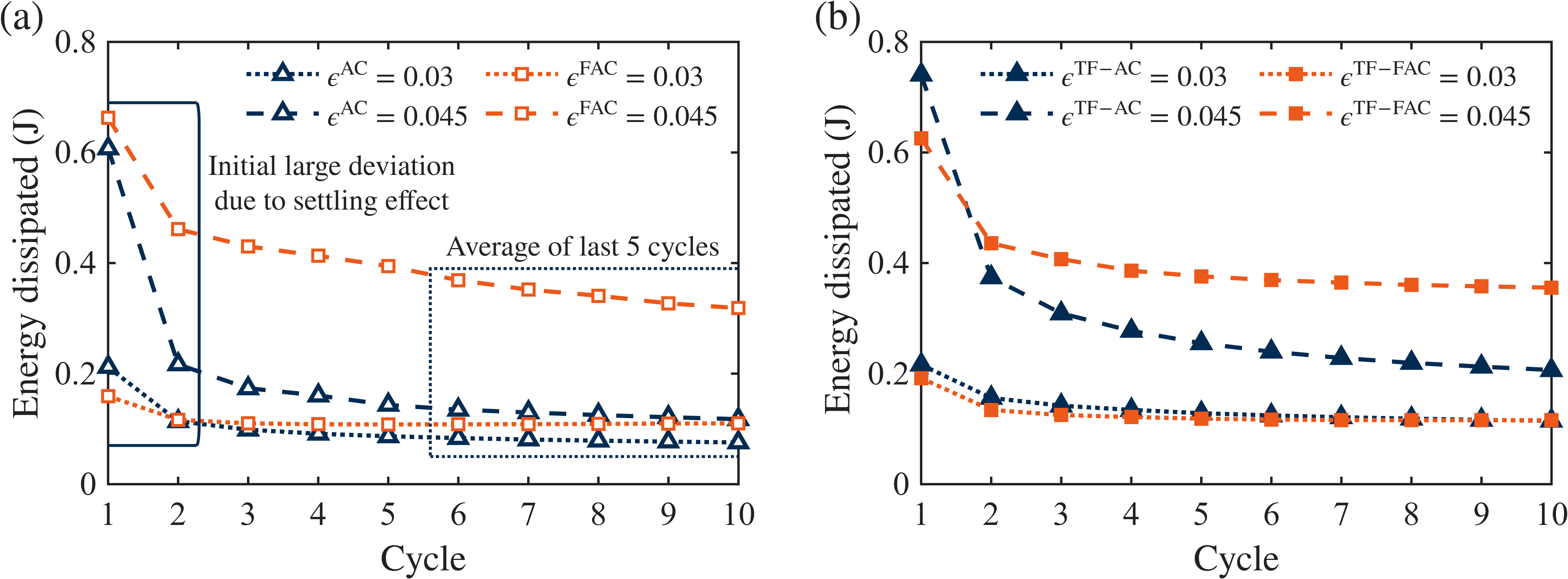}
\caption{Dissipated energy per cycle for (a) AC and FAC lattices, (b) TF-AC and TF-FAC lattices. Dotted lines denote energy dissipated at $\epsilon_{\mathrm{eng}|y}=0.03$ and dashed lines denote $0.045$.}
\label{fig:energy_per_cycle}
\end{figure}

Each specimen was subjected to 10 loading--unloading cycles at prescribed maximum strains. The energy dissipated in the $n$-th cycle is evaluated from the area enclosed by the loading--unloading curve,
\begin{equation}
E^{\mathrm{Diss}} = \oint F\,\mathrm{d}\delta.
\label{eq:Ediss_cyclic}
\end{equation} 
The first few cycles show a pronounced settling response (Fig.~\ref{fig:energy_per_cycle}). This response is attributed to gap closure, specimen--platen seating, and stabilization of the internal contact state, as reflected in the initial \(\sigma_{\mathrm{eng}|y} - \epsilon_{\mathrm{eng}|y}\) loops in  Fig.~\ref{fig:cyclic_dissipation_loops}. Similar first-cycle softening followed by partial stabilization has been reported in cyclic tests of polymeric and architected materials~\cite{Wan2025,Cao2026}. To compare the stable response, the dissipated energy values reported below are averaged over the last five cycles.

\subsubsection{Unfilled lattices: friction versus plasticity}
\label{subsec:result_cyclic_unfill}

The unfilled cyclic response separates the role of plasticity from the role of friction. In the AC lattice, the loading--unloading loops are narrow and pinched, meaning that the loading and unloading paths remain close to each other and only a small amount of energy is dissipated. Once the applied strain exceeds the strain at which AC reaches $\sigma_{\max}^{\mathrm{AC}}$ in monotonic loading, the loop area increases, but the dissipation is then mainly associated with plastic deformation of the struts. This type of dissipation is not ideal for repeated use because it is accompanied by permanent deformation and progressive degradation.

The FAC lattice shows a different response. Contact between the frictional and re-entrant struts creates a loading--unloading offset: during loading, sliding friction resists compression, while during unloading the sliding direction reverses and the friction force changes direction. This produces wider loops and a larger enclosed area than in AC. Similar friction-induced loading--unloading offsets have been reported in deterministic friction-based metamaterials, where internal contact pairs generate repeatable Coulomb-friction losses while the elastic frame provides shape recovery~\cite{Garland2020,DongwuLi2026,Patil2023}.

From Fig.~\ref{fig:cyclic_dissipation_loops}~(a) at $\epsilon_{\mathrm{eng}|y}=0.03$, this mechanism is especially clear. The applied strain is above the strain at which AC reaches $\sigma_{\max}^{\mathrm{AC}}$, so AC already dissipates partly through plastic deformation. In contrast, FAC is still below the strain at which it reaches $\sigma_{\max}^{\mathrm{FAC}}$, so its energy dissipation is consistent with a substantial contribution from frictional sliding rather than yielding. The average energy dissipated by FAC over the last five cycles is approximately $1.4$ times that of AC, showing that the frictional strut increases cyclic dissipation before significant material damage becomes active. At $\epsilon_{\mathrm{eng}|y}=0.045$, the difference becomes stronger (compare the orange and blue loops in Fig.~\ref{fig:cyclic_dissipation_loops}~(b)). FAC still shows a much wider loading--unloading loop than AC, and the average dissipated energy becomes approximately $2.6$ times that of AC. At this strain, friction remains the main additional dissipation mechanism, although inelastic deformation may also begin to contribute because the strain is close to the FAC peak-stress strain. The frictional strut introduces controlled sliding before the response becomes dominated by post-peak deformation, giving FAC a larger cyclic dissipation capacity than AC within the tested strain range.

RAC was not considered for cyclic dissipation because its useful repeatable window is very small. Below its peak strain, the deformation is nearly elastic and little energy is dissipated. Above its peak strain, the bonded reinforcement causes premature buckling and loss of stability, as shown in Fig.~\ref{fig:unfill-fill}(a). Neither regime provides a useful repeatable damping mechanism.

\subsubsection{Tailored-filled lattices: matrix-assisted frictional dissipation}
\label{subsec:result_cyclic_fill}

The tailored-filled cyclic response shows how matrix confinement interacts with the frictional mechanism. The matrix increases the stress level and contributes to energy dissipation through deformation of the confined polymer. The key question is whether the matrix replaces the friction mechanism or supports it. The loading--unloading loops in Fig.~\ref{fig:cyclic_dissipation_loops}(c,d) show that, in TF-FAC, the second case occurs: the tailored matrix adds confinement while the FAC sliding pathway remains active.

At $\epsilon_{\mathrm{eng}|y}=0.03$, TF-AC and TF-FAC dissipate nearly the same amount of energy: approximately $119~\mathrm{mJ}$ for TF-AC and $116~\mathrm{mJ}$ for TF-FAC. Despite these similar values, the underlying mechanisms differ. For TF-AC, this strain is close to, but still below, the peak-stress strain listed in Table~\ref{tab:summary_all_result}. Its energy dissipated loop mainly reflects matrix deformation and lattice elasticity rather than post-peak damage. In contrast, TF-FAC remains far below its peak-stress strain, with a stress level much lower than $\sigma_{\max}^{\mathrm{TF\text{-}FAC}}$. The load is still carried primarily by the lattice, while sliding contact provides the dominant dissipative contribution. Hence, the comparable dissipated energies do not indicate identical mechanisms: TF-AC dissipates energy mainly through confined-matrix deformation, whereas TF-FAC does so mainly through frictional sliding.

At $\epsilon_{\mathrm{eng}|y}=0.045$, the responses of the two tailored-filled lattices diverge clearly. This strain lies beyond the peak-stress strain of TF-AC but remains below that of TF-FAC. TF-AC has already entered the post-peak regime, where matrix deformation and damage-related processes contribute to the dissipated energy-loop area. In contrast, TF-FAC remains within its pre-peak loading range, allowing frictional sliding to provide sustained dissipation without relying on post-peak collapse. Owing to this sustained sliding, TF-FAC develops a much wider loading--unloading loop, with an average dissipated energy approximately $1.6$ times that of TF-AC. The larger imposed strain promotes greater sliding at the FAC contact, while the tailored matrix supports the cell walls and delays the onset of damage-dominated collapse. The matrix does not replace the frictional mechanism; it extends the strain range over which frictional sliding remains effective.

The cyclic results support the same design hierarchy observed in monotonic loading. AC dissipates little energy unless plastic deformation is activated. FAC increases dissipation by adding a controlled frictional sliding mechanism. TF-AC increases the loop area through matrix confinement, but at larger strain part of its dissipation is linked to post-peak deformation. TF-FAC provides the most useful combination: the tailored matrix stabilizes the compressive response, while the frictional interface produces a large and repeatable loading--unloading loop. This makes TF-FAC the most promising configuration for repeated large-strain energy-dissipation applications.

\subsection{Parametric influence of frictional-strut parameters}
\label{subsec:parametric_fric}

The monotonic and cyclic results identified a central condition behind the favorable FAC and TF-FAC responses: the frictional strut must engage and slide reliably without locking prematurely or losing contact. This behavior depends on both the interface properties and the frictional-strut geometry. With the friction coefficient fixed at $\mu=0.3$, the present FE study isolates the effects of contact location, strut thickness $t_f$, and base angle $\alpha$. Contact location determines whether sliding is sustained, while $t_f$ and $\alpha$ govern the stiffness, force transfer, and contact orientation of the engaged strut.

\begin{figure}[H]
\centering
\includegraphics[width=0.99\linewidth]{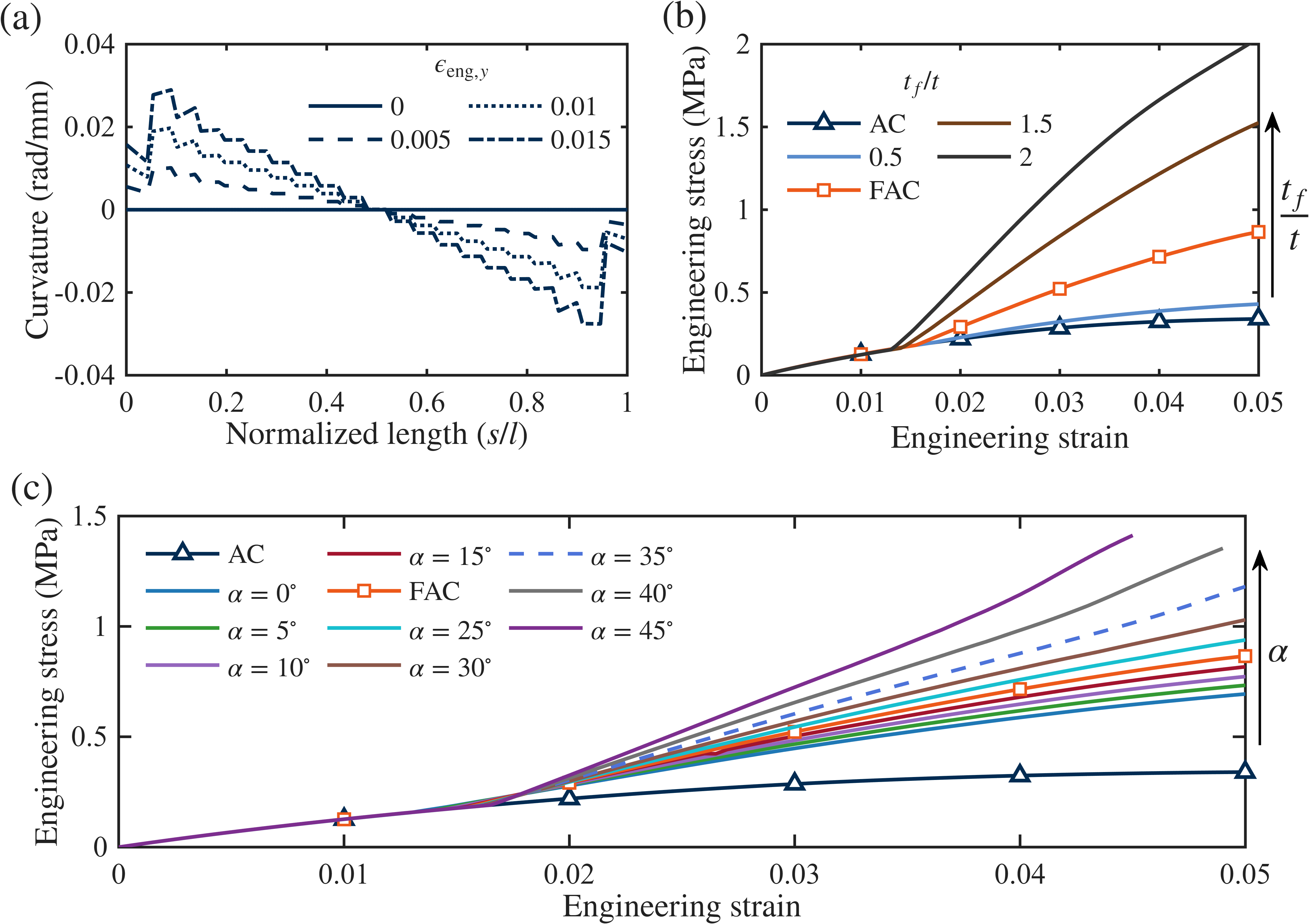}
\caption{Parametric influence of the FAC geometry on the mechanical response: (a) contact location $\varphi=s/l$, (b) frictional-strut thickness ratio $t_f/t$, and (c) base angle $\alpha$.}
\label{fig:parametric_fric}
\end{figure}

\begin{enumerate}
    \item \textbf{Contact location:} The contact point should be placed near the middle of the re-entrant strut. Fig.~\ref{fig:parametric_fric}(a) shows that the curvature changes strongly near the two nodes, but remains small near the mid-span region ($\varphi=s/l\approx0.5$) over the full strain range. This matters because large curvature changes can either close the gap too quickly or open it completely. If contact occurs near the lower node, the struts lock early. If contact occurs near the upper node, the gap opens and the frictional strut disengages. Near mid-span, the curvature variation is small enough to maintain sliding contact during compression. This is why the selected FAC geometry places the contact near $s/l\approx0.5$.

    \item \textbf{Frictional-strut thickness:} The thickness was varied over $0.5\le t_f/t\le 2$ at fixed $t=1~\mathrm{mm}$. As shown in Fig.~\ref{fig:parametric_fric}(b), increasing $t_f/t$ raises the stress because the frictional strut becomes stiffer and carries a larger share of the load. This gain is obtained by stiffening the frictional branch rather than by improving sliding: at $t_f/t=2$ the response rises monotonically to a stress comparable to the RAC peak reported in Table~\ref{tab:summary_all_result}, corresponding to the rigidly constrained limit $\zeta_f\rightarrow\infty$ identified in Section~\ref{sec:theory_frame}, in which the added member acts as a bonded reinforcement rather than a sliding one. A matched thickness, $t_f\approx t$, is retained as the compromise: stiff enough to contribute to load-carrying capacity, but compliant enough to deform with the re-entrant member and maintain sliding.

    \item \textbf{Frictional-strut angle $\alpha$:} The angle was varied from $0^\circ$ to $45^\circ$ in $5^\circ$ steps at fixed $t_f=t=1~\mathrm{mm}$. The stress level increases with $\alpha$ (Fig.~\ref{fig:parametric_fric}(c)), which sets the compliance of the frictional branch and the orientation of the contact force, but the sensitivity is nonuniform: responses for $\alpha\le15^\circ$ collapse into a narrow band, whereas above $35^\circ$ the strut deforms less compatibly with the re-entrant bending mode and the response becomes increasingly constrained, losing stability at $\alpha=45^\circ$ before the end of the stroke. A moderate range, $15^\circ\le\alpha\le35^\circ$, captures most of the achievable gain while retaining a margin below this regime; the reference design ($\alpha=20^\circ$) lies within it.
\end{enumerate}

In short, contact location is the primary requirement for reliable sliding. If it is poorly selected, changes in $t_f$ or $\alpha$ cannot recover sustained frictional engagement. The same design constraint applies to all three parameters: when pushed too far, they reduce the sliding compatibility needed for the frictional mechanism to remain active. The specific ranges identified here depend on the selected geometry, relative member stiffnesses, friction coefficient, yield strain, and contact compliance. A change of material may shift the practical operating window through differences in friction, yield strain, surface compliance, and relative member stiffness. The underlying rule remains material-independent: reliable friction requires a balance between load-carrying capacity and the bending compliance needed to keep the struts sliding.

\subsection{Discussion: mechanism comparison and design implications}
\label{subsec:discussion}

Table~\ref{tab:summary_all_result} collects the performance metrics for all configurations. Across them, three mechanisms govern the response: bending of the re-entrant struts (all cells), frictional sliding (FAC-based cells), and plane-strain matrix confinement (tailored-filled cells). How these combine sets each cell's place in a single trade-off between peak load, usable stroke, and mass.

\begin{table}[H]
\centering
\caption{Summary of key performance metrics for the unfilled and tailored-filled lattices under compression. Quantities carrying the subscript $0.4$ are evaluated at $\epsilon_{\mathrm{eng}|y}=0.4$, while $E^{\mathrm{Diss}}_{0.03}$ and $E^{\mathrm{Diss}}_{0.045}$ are averaged over cycles 6--10 at the corresponding maximum strains. Entries marked ``--'' were not evaluated because RAC and TF-RAC buckled before reaching the prescribed strain limit.}
\label{tab:summary_all_result}
\begin{tabular}{@{}ccccccccc@{}}
\toprule
Type
&
\begin{tabular}[c]{@{}c@{}}
$\sigma_{\max}$\\
(MPa)
\end{tabular}
&
\begin{tabular}[c]{@{}c@{}}
$\epsilon_{\sigma_{\max}}$
\end{tabular}
&
\begin{tabular}[c]{@{}c@{}}
$EA_{0.4}$\\
(J)
\end{tabular}
&
\begin{tabular}[c]{@{}c@{}}
$SEA_{0.4}$\\
(J/g)
\end{tabular}
&
\begin{tabular}[c]{@{}c@{}}
$\sigma_{\mathrm{mean},0.4}$\\
(MPa)
\end{tabular}
&
\begin{tabular}[c]{@{}c@{}}
$\eta_{0.4}$\\
(\%)
\end{tabular}
&
\begin{tabular}[c]{@{}c@{}}
$E^{\mathrm{Diss}}_{0.03}$\\
(mJ)
\end{tabular}
&
\begin{tabular}[c]{@{}c@{}}
$E^{\mathrm{Diss}}_{0.045}$\\
(mJ)
\end{tabular}
\\
\midrule
AC  & 0.25 & 0.025 & 5.4  & 0.26 & 0.099 & 40 & 79 & 125 \\
FAC & 0.74 & 0.050 & 14.0 & 0.47 & 0.258 & 35 & 109 & 321 \\
RAC & 1.92 & 0.023 & --   & --   & --    & -- & -- & -- \\
TF-AC   & 0.33 & 0.036 & 15.9 & 0.17 & 0.293 & 89 & 119 & 221 \\
TF-FAC & 0.90 & 0.053 & 35.2 & 0.34 & 0.649 & 72 & 116 & 361 \\
TF-RAC & 2.18 & 0.024 & --   & --   & --    & -- & -- & --\\
\bottomrule
\end{tabular}

\end{table}

\subsubsection*{Mechanism roles}
The three mechanisms act on different parts of the response. Contact-induced elastic load sharing raises the FAC stiffness and peak load, while frictional sliding adds dissipation without suppressing the auxetic kinematics. FAC improves on AC in stress, energy absorption, and cyclic dissipation. Bonded reinforcement (RAC) maximizes peak stress but switches the load path from bending to stretching, severely reducing the usable stroke: it loses stability near the AC peak strain. Matrix confinement acts mainly after the peak, raising the mean crushing stress and sustaining load throughout the remaining stroke. It substantially improves the crushing efficiency of the foldable cells but cannot rescue the overly stiff reinforced cell, which still loses stability prematurely when filled (TF-RAC).

\subsubsection*{The central trade-off}

Friction and confinement are complementary and combine most effectively in TF-FAC, which alone pairs a high peak, a high plateau, and a long stroke. It absorbs the most total energy and dissipates the most per cycle at large strain. The cost is mass: the polymer insert reduces its SEA to $0.34~\mathrm{J/g}$, below unfilled FAC at $0.47~\mathrm{J/g}$. Thus, the preferred configuration depends on whether the design is governed by absolute energy-absorption capacity or by mass-normalized efficiency.

\subsubsection*{Design guidance}

Three rules follow for using these architectures:
\begin{itemize}
    \item \textbf{Friction must be allowed to slide.} It is effective only while contact is maintained; early locking or loss of contact removes the dissipation. The sliding window is set geometrically --- mid-span contact, $t_f\approx t$, and $15^\circ\leq\alpha\leq35^\circ$ preserve compatible sliding and avoid the constrained response and premature instability observed at larger angles. 
    \item \textbf{Confine, but do not fill completely.} Matrix confinement adds plateau stress and crushing efficiency, but full filling mechanically locks the sliding interface; tailored filling is the compromise that keeps sliding open while still confining the matrix.
    \item \textbf{Match the cell to the constraint.} Use unfilled FAC when mass governs (wearable or aerospace protection); use TF-FAC when absolute energy absorption, crushing stability, and sustained load govern (fixed barriers, structural crash protection). Reinforced (RAC) cells suit only high-stiffness, low-stroke roles.
\end{itemize}

\subsubsection*{Scope and limitations}

The quantitative results are specific to the tested Iron--PLA base material, the calibrated friction coefficient, and the selected geometry. Although a uniform scaling of all member moduli does not alter the normalized elastic predictions, friction, yield strain, surface compliance, and relative member stiffness can shift the practical sliding and locking boundaries. The study is also quasi-static, so rate-dependent and viscoelastic effects under impact loading remain to be characterized.
\section{Conclusion}
\label{sec:conclusion}

This study developed and evaluated re-entrant auxetic lattices enhanced by two distinct mechanisms: frictional sliding between internal struts and matrix confinement arising from incompressibility under plane-strain compression. The results show that these mechanisms act on different parts of the compressive response. Frictional sliding increases load-carrying capacity and cyclic energy dissipation while preserving the auxetic collapse mode, whereas tailored matrix filling stabilizes the post-peak response and increases the usable crushing stroke. By combining the two mechanisms in the TF-FAC architecture, peak stress, plateau stability, energy absorption, and sustained dissipation can be improved without sacrificing the auxetic behavior. The main conclusions are:

\begin{itemize}
    \item Closed-form expressions were derived for the effective Poisson's ratio and Young's modulus of the FAC and RAC unit cells and compared against elastic FE simulations and experiments in the small-strain regime. Since these expressions relate the effective properties directly to the cell geometry, they provide a useful design tool for preliminary stiffness and auxeticity estimates without requiring a separate simulation for each configuration.

    \item The FAC and RAC architectures represent two different routes for increasing stiffness, with very different consequences for deformation tolerance. In FAC, the frictional strut increases peak stress, energy absorption, and cyclic energy dissipation relative to AC while preserving the negative-Poisson-ratio response. In RAC, bonding the added strut activates a stronger stretching-dominated load path and produces the highest peak stress, but it suppresses the progressive auxetic collapse mode and causes early instability. Frictional sliding is more effective than bonding when the objective is to increase load-carrying capacity while retaining a large deformation stroke.

    \item Matrix confinement primarily improves the post-peak response. By restricting lateral deformation of the nearly incompressible polymer under plane-strain compression, the tailored matrix raises the plateau stress and substantially improves crushing efficiency. This mechanism stabilizes the collapse of foldable AC- and FAC-type lattices, but it is less effective in RAC-type lattices because premature buckling/failure of the bonded reinforcement limits the usable crushing stroke.

    \item The placement of the matrix is critical. Full filling increases confinement, but it can also obstruct the sliding interface in FAC and suppress the frictional mechanism. Tailored filling avoids matrix placement at the contact interface while retaining matrix in the remaining cell interior. This allows frictional sliding and matrix confinement to remain active simultaneously.

    \item Among all tested configurations, TF-FAC provided the best absolute energy-absorption performance. It achieved the highest absorbed energy, $EA_{0.4}=35.2~\mathrm{J}$, and the highest cyclic energy dissipation at the higher cyclic strain, $E^{\mathrm{Diss}}_{0.045}=361~\mathrm{mJ}$ per cycle. These values correspond to improvements of approximately $552\%$ and $189\%$, respectively, relative to AC. However, the added matrix increases the weight, making unfilled FAC the most mass-efficient option. FAC is preferable when specific energy absorption is the primary constraint, whereas TF-FAC is preferable when absolute energy absorption, plateau stability, and repeatable large-strain dissipation are the main design requirements.
\end{itemize}

Overall, friction and tailored matrix confinement provide complementary design routes for improving re-entrant auxetic lattices. Their combination enables high energy absorption and stable cyclic performance while preserving the auxetic collapse mode. The framework identifies mechanism-level design principles that can be tested in other material systems. Extension to impact and blast loading requires rate-dependent material characterization and dynamic validation.

\section*{Declaration of competing interest}
The authors declare that they have no known competing financial interests or personal relationships that could have appeared to influence the work reported in this paper.
\section*{Acknowledgments}

The authors acknowledge the support of the Technion -- Israel Institute of Technology. Pavel~I.~Galich acknowledges support from the MIT--Israel Lockheed Martin Seed Fund. The authors also gratefully acknowledge Prof.~Zachary Cordero for insightful discussions on frictional mechanical metamaterials during Pavel~I.~Galich's visits to MIT, which helped motivate the friction-enabled concepts developed in this work.
\section*{Data availability}
All data supporting the findings of this study are included in the article, and no additional source data is required.

\newpage
\appendix
\renewcommand{\theequation}{A.\arabic{equation}}
\setcounter{equation}{0}
\setcounter{figure}{0}
\section{Analytical modeling of unit cells}
\label{app:derivations}

\begin{figure}
\centering
\includegraphics[width=1\linewidth]{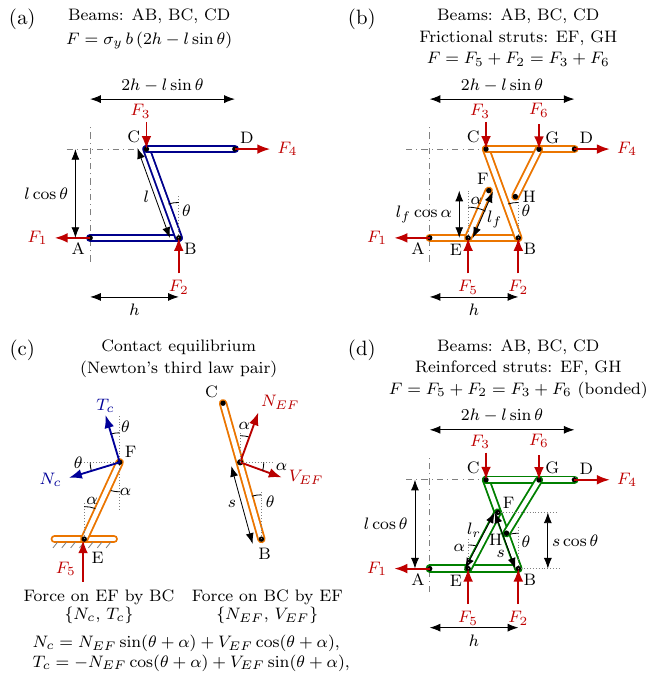}
\caption{Free-body diagrams of the quarter cells under uniaxial compression: (a) AC, (b) FAC, (c) Contact equilibrium of the FAC frictional strut, resolving the contact interaction into $\{N_c,T_c\}$ on $EF$ and $\{N_{EF},V_{EF}\}$ on $BC$, and (d) RAC.} 
\label{fig:FBD}
\end{figure}

All three cells share the quarter-cell construction shown in Fig.~\ref{fig:FBD}. The inclined re-entrant strut $BC$ has length $l$ and initial inclination $\theta$ from the vertical. Its undeformed height and width are
\begin{equation}
H=l\cos\theta,
\qquad
W=2h-l\sin\theta.
\label{eq:cell_dimensions_app}
\end{equation}
Let $\delta H$ and $\delta W$ denote signed changes in height and width, respectively; hence, $\delta H<0$ under compression. Taking $\sigma_{\mathrm{eng}|y}>0$ and $F>0$ as compressive magnitudes gives
\begin{equation}
F=\sigma_{\mathrm{eng}|y}bW,
\qquad
\epsilon_{\mathrm{eng}|y}=\frac{\delta H}{H},
\qquad
\epsilon_{\mathrm{eng}|x}=\frac{\delta W}{W},
\qquad
\nu_{yx}=-\frac{\epsilon_{\mathrm{eng}|x}}{\epsilon_{\mathrm{eng}|y}}.
\label{eq:macroscopic_measures_app}
\end{equation}
The struts are modeled as Euler--Bernoulli beams. Consistent with Eq.~\eqref{eq:plane_strain_beam_modulus}, $E$, $E_f$, and $E_r$ denote the reduced plane-strain beam moduli. The geometric AC estimate treats the re-entrant strut as inextensible and describes its motion through a small rotation. The post-contact FAC expression uses a reduced lateral-stiffness approximation, while the RAC estimate retains the leading-order axial projection of the bonded reinforcements. Both axial and bending energies are included in the AC and FAC effective-modulus calculations; the RAC expression retains only the leading stretching-dominated contribution. Except when $F_{\mathrm{app}}$ accounts for friction, $F$ represents the recoverable elastic force.

\subsection{AC unit cell}
\label{app:AC}

\noindent\emph{Kinematics and Poisson's ratio:}
A small positive rotation $\delta\theta$ of strut $BC$ produces
\begin{equation}
\delta H=-l\sin\theta\,\delta\theta,
\qquad
\delta W=-l\cos\theta\,\delta\theta.
\label{eq:AC_kinematics_app}
\end{equation}
Substitution into Eq.~\eqref{eq:macroscopic_measures_app} gives
\begin{equation}
\begin{aligned}
\epsilon_{\mathrm{eng}|y}=-\tan\theta\,\delta\theta, \qquad
\epsilon_{\mathrm{eng}|x}=-\frac{l\cos\theta}{2h-l\sin\theta}\,\delta\theta, \qquad
\nu_{yx}^{\mathrm{AC}}=-\frac{l\cos^2\theta}{(2h-l\sin\theta)\sin\theta}.
\end{aligned}
\label{eq:nu_AC_app}
\end{equation}

\noindent\emph{Strain energy and modulus:}
Under quarter-cell symmetry, the horizontal members are treated as rigid guides and their deformation energy is neglected. The inclined strut carries $N_{BC}=F\cos\theta$ and $V_{BC}=F\sin\theta$. Treating it as a guided cantilever gives
\begin{equation}
\begin{aligned}
U_{\mathrm{total}} =U_{BC}^{\mathrm{axial}}+U_{BC}^{\mathrm{bend}} =\frac{N_{BC}^2l}{2EA}+\frac{V_{BC}^2l^3}{24EI} = F^2\left(\frac{l\cos^2\theta}{2EA}+\frac{l^3\sin^2\theta}{24EI}\right).
\end{aligned}
\label{eq:U_AC_app}
\end{equation}
Castigliano's theorem then gives the positive shortening magnitude and vertical compliance as
\begin{equation}
|\delta H|=\frac{\partial U_{\mathrm{total}}}{\partial F}=c_{BC}F,
\qquad
c_{BC}=\frac{l\cos^2\theta}{EA}+\frac{l^3\sin^2\theta}{12EI}.
\label{eq:c_BC_app}
\end{equation}
Using $|\epsilon_{\mathrm{eng}|y}|=|\delta H|/H$, $A=bt$, and $I=bt^3/12$ yields
\begin{equation}
\begin{aligned}
|\epsilon_{\mathrm{eng}|y}|
&=\frac{F}{12EI}
\left(t^2\cos\theta+\frac{l^2\sin^2\theta}{\cos\theta}\right),\\
E_y^{\mathrm{AC}}
&=\frac{\sigma_{\mathrm{eng}|y}}{|\epsilon_{\mathrm{eng}|y}|}
=\frac{12EI\cos\theta}
{b(2h-l\sin\theta)\left(t^2\cos^2\theta+l^2\sin^2\theta\right)}.
\end{aligned}
\label{eq:Ey_AC_app}
\end{equation}
For $l/t\gg1$, the axial term becomes negligible and Eq.~\eqref{eq:Ey_AC_app} reduces to the bending-dominated Gibson--Ashby form~\cite{Gibson1982}.

\subsection{FAC unit cell}
\label{app:FAC}

\noindent\emph{Kinematics and Poisson's ratio:}
Before contact, the FAC cell follows the AC kinematics,
\begin{equation}
\nu_{yx}^{\mathrm{FAC}}
=
\nu_{yx}^{\mathrm{AC}}
=
-\frac{l\cos^2\theta}
{\left(2h-l\sin\theta\right)\sin\theta}.
\end{equation}
After contact, the frictional strut partially restrains the lateral contraction generated by the re-entrant strut. This effect is represented by opposing the AC target displacement
\begin{equation}
\delta W^{\mathrm{AC}}
=
-l\cos\theta\,\delta\theta
\end{equation}
through an effective lateral restraint. Lateral equilibrium at the contact node gives
\begin{equation}
k_1
\left(
\delta W^{\mathrm{AC}}-\delta W^{\mathrm{FAC}}
\right)
-
k_2\delta W^{\mathrm{FAC}}
=
0,
\qquad
\delta W^{\mathrm{FAC}}
=
\frac{\delta W^{\mathrm{AC}}}{1+\zeta_f},
\qquad
\zeta_f
=
\frac{k_2}{k_1}.
\end{equation}

Here, $k_1$ is obtained by expressing the vertical stiffness ($1/c_{BC}$) of the AC mechanism. Since the AC kinematics gives \(\delta H = \tan\theta\,\delta W^{\mathrm{AC}}\), the corresponding lateral stiffness is
\begin{equation}
k_1 = \frac{\tan^2\theta}{c_{BC}} = \frac{\tan^2\theta}
{\dfrac{l\cos^2\theta}{EA}
+\dfrac{l^3\sin^2\theta}{12EI}}.
\end{equation}

For a contact point located at $s=\varphi l$, its displacement normal to the frictional strut is approximated as
\begin{equation}
\delta_\perp
\simeq
s\cos(\theta+\alpha)\,\delta\theta
=
-\varphi\sec\theta\cos(\theta+\alpha)\,
\delta W^{\mathrm{AC}}.
\end{equation}
Using the transverse bending stiffness $3E_fI_f/l_f^3$ gives
\begin{equation}
k_2
\simeq
\varphi^2\sec^2\theta
\left(
\frac{3E_fI_f}{l_f^3}
\right)
\cos^2(\theta+\alpha).
\end{equation}
Consequently,
\begin{equation}
\zeta_f
\simeq
\varphi^2\sec^2\theta
\left(
\frac{3E_fI_f}{l_f^3}
\right)
\cos^2(\theta+\alpha)
\left[
\frac{l\cos^2\theta}{EA}
+
\frac{l^3\sin^2\theta}{12EI}
\right]
\frac{1}{\tan^2\theta}.
\label{eq:zeta_fac_general_app}
\end{equation}

For slender re-entrant struts, the bending contribution dominates the AC compliance, and Eq.~\eqref{eq:zeta_fac_general_app} reduces to
\begin{equation}
\zeta_f
\simeq
\frac{1}{4}\,
\varphi^2
\frac{E_fI_f}{EI}
\left(
\frac{l}{l_f}
\right)^3
\cos^2(\theta+\alpha).
\label{eq:zeta_fac_slender_app}
\end{equation}

The post-contact FAC strains are then
\begin{equation}
\epsilon_{\mathrm{eng}|y}^{\mathrm{FAC}}
=
-\tan\theta\,\delta\theta,
\qquad
\epsilon_{\mathrm{eng}|x}^{\mathrm{FAC}}
=
-\frac{1}{1+\zeta_f}
\frac{l\cos\theta}
{2h-l\sin\theta}\,
\delta\theta,
\end{equation}
and the effective Poisson's ratio becomes
\begin{equation}
\nu_{yx}^{\mathrm{FAC}}
=
\frac{\nu_{yx}^{\mathrm{AC}}}{1+\zeta_f}
=
-\frac{1}{1+\zeta_f}
\frac{l\cos^2\theta}
{\left(2h-l\sin\theta\right)\sin\theta}.
\label{eq:nu_FAC_contact}
\end{equation}
Thus, $\zeta_f=0$ recovers the AC response, whereas increasing $\zeta_f$ progressively suppresses the lateral contraction and makes the FAC response less auxetic.

\noindent\emph{Post-contact load sharing:}
As shown in Fig.~\ref{fig:FBD}(b), $F_2$ and $F_5$ are the vertical forces carried by the re-entrant and frictional load paths, respectively, with $F_3=F_2$ and $F_6=F_5$ by symmetry. Treating the two paths as parallel branches subjected to the same shortening gives
\begin{equation}
F=F_2+F_5,
\qquad
|\delta H|=c_{BC}F_2=(c_{EF}+c_{GH})F_5.
\label{eq:FAC_equilibrium_compatibility}
\end{equation}
The combined vertical compliance of the two frictional-strut segments, including axial and bending deformation, is
\begin{equation}
c_{EF}+c_{GH}
=2\left[
\frac{l_f\cos^2\alpha}{E_fA_f}
+\frac{l_f^3\sin^2\alpha}{3E_fI_f}
\right].
\label{eq:FAC_cEFGH}
\end{equation}
Eq.~\eqref{eq:FAC_equilibrium_compatibility} gives
\begin{equation}
F_2=F\frac{c_{EF}+c_{GH}}{c_{BC}+c_{EF}+c_{GH}},
\qquad
F_5=F\frac{c_{BC}}{c_{BC}+c_{EF}+c_{GH}},
\label{eq:FAC_force_partition_app}
\end{equation}
and 
\begin{equation}
|\delta H|=c^{\mathrm{FAC}}F,
\qquad
c^{\mathrm{FAC}}=
\frac{c_{BC}(c_{EF}+c_{GH})}{c_{BC}+c_{EF}+c_{GH}}.
\label{eq:FAC_effective_compliance}
\end{equation}
Using Eqs.~\eqref{eq:cell_dimensions_app} and \eqref{eq:macroscopic_measures_app}, together with $E_f=E$, $A_f=A=bt$, and $I_f=I=bt^3/12$, gives Eq.~\eqref{eq:Ey_FAC_nondim_main}. The result retains both axial and bending deformation and remains finite as $\alpha\rightarrow0$. This parallel-branch idealization neglects shear deformation, joint deformation, local contact compliance, and deformation of the contacted portion of $BC$ within the frictional load path.

\noindent\emph{Frictional contribution:}
Within the same force-partition approximation, let $N_{EF}>0$ and
$V_{EF}$ denote the compressive axial force and signed transverse force,
respectively, in the lower frictional strut. Let $N_c\geq0$ and $T_c$
denote the normal and signed tangential contact reactions. Complete force
equilibrium at the contact gives
\begin{equation}
\begin{aligned}
N_c
&=
N_{EF}\sin(\theta+\alpha)
+
V_{EF}\cos(\theta+\alpha),\\
T_c
&=
-N_{EF}\cos(\theta+\alpha)
+
V_{EF}\sin(\theta+\alpha).
\end{aligned}
\label{eq:FAC_contact_projection_app}
\end{equation}
Thus, both the axial and transverse member forces contribute to the
normal contact reaction. The vertical force carried by the frictional
branch is
\begin{equation}
F_5
=
N_{EF}\cos\alpha
-
V_{EF}\sin\alpha
=
N_c\sin\theta
-
T_c\cos\theta.
\end{equation}
For sustained sliding during the monotonic compression considered here,
the tangential reaction satisfies
\begin{equation}
T_c=-\mu N_c.
\end{equation}
It follows that
\begin{equation}
N_c
=
\frac{F_5}
{\sin\theta+\mu\cos\theta}.
\end{equation}
Using Eq.~\eqref{eq:FAC_force_partition_app}, define
\begin{equation}
\kappa_N
=
\frac{c_{BC}}
{c_{BC}+c_{EF}+c_{GH}}
\frac{1}
{\sin\theta+\mu\cos\theta},
\label{eq:kappa_N_appx}
\end{equation}
so that
\begin{equation}
N_c\simeq\kappa_NF.
\label{eq:FAC_contact_force_app}
\end{equation}
This estimate retains the axial-force, transverse-force, and tangential
contact-reaction contributions to the local contact equilibrium. The
branch force $F_5$ itself remains based on the scalar frictionless
parallel-branch approximation in
Eq.~\eqref{eq:FAC_force_partition_app}.

For the considered instantaneous configuration, the sliding increment
at each of the two equivalent interfaces is approximated by
\begin{equation}
\left|\mathrm{d}\Delta_{\mathrm{slide}}^{(i)}\right|
\simeq
\varphi\sec\theta\,\mathrm{d}|\delta H|
\quad (i=1,2),
\label{eq:FAC_sliding_increment_app}
\end{equation}
where $\theta$ and $\varphi$ are evaluated at the considered
configuration and $\mathrm d|\delta H|>0$ during monotonic compression.
The corresponding positive increment of frictional dissipation is
\begin{equation}
\mathrm d\mathcal D_{\mathrm{fric}}
=
\sum_{i=1}^{2}
\mu N_c
\left|\mathrm d\Delta_{\mathrm{slide}}^{(i)}\right|
\simeq
2\mu N_c\varphi\sec\theta\,\mathrm d|\delta H|.
\label{eq:FAC_friction_work}
\end{equation}
Because
$\mathrm dU_{\mathrm{el}}=F\,\mathrm d|\delta H|$,
the incremental work balance gives
\begin{equation}
F_{\mathrm{app}}\,\mathrm d|\delta H|
=
\mathrm dU_{\mathrm{el}}
+
\mathrm d\mathcal D_{\mathrm{fric}}
\simeq
\left(
F+2\mu N_c\varphi\sec\theta
\right)
\mathrm d|\delta H|.
\label{eq:FAC_incremental_balance_app}
\end{equation}
Substitution of Eq.~\eqref{eq:FAC_contact_force_app} gives
\begin{equation}
F_{\mathrm{app}}
\simeq
F\left(
1+2\mu\kappa_N\varphi\sec\theta
\right),
\label{eq:FAC_applied_force_app}
\end{equation}
and
\begin{equation}
E_{y,\mathrm{app}}^{\mathrm{FAC}}
\simeq
E_y^{\mathrm{FAC}}
\left(
1+2\mu\kappa_N\varphi\sec\theta
\right).
\label{eq:Ey_FAC_app_appx}
\end{equation}
Eq.~\eqref{eq:Ey_FAC_app_appx} is a local estimate of the apparent loading modulus. It applies while both contacts remain closed and undergo sustained sliding.

\subsection{RAC unit cell}
\label{app:RAC}

\noindent\emph{Kinematics and Poisson's ratio:}
Bonding suppresses sliding and strongly restrains the lateral motion associated with rotation of the re-entrant strut, as illustrated in Fig.~\ref{fig:FBD}(d). Unlike AC, the bonded RAC does not retain a single-rotation deformation mechanism because the translations and rotations of the bonded joints are coupled. In the idealized limit in which the reinforcement completely suppresses the bending-induced lateral motion,
\begin{equation}
\delta W_{\mathrm{bend}}\simeq0,
\qquad
\nu_{yx}^{\mathrm{RAC}}\big|_{\mathrm{bend}}\rightarrow0.
\label{eq:RAC_bending_poisson_app}
\end{equation}
This bending-suppressed limit corresponds to $\zeta_f\rightarrow\infty$ in Eq.~\eqref{eq:nuyx_FAC_post}.

A finite lateral strain can nevertheless arise from the axial component of the reinforcement deformation. The vertical displacement of each bonded attachment point is approximated as $\varphi|\delta H|$, where $\varphi=s/l$. Projecting this displacement onto the axis of a reinforcement inclined at angle $\alpha$ gives
\begin{equation}
|\Delta l_r|
\simeq
\varphi|\delta H|\cos\alpha.
\label{eq:RAC_reinforcement_shortening_app}
\end{equation}
The horizontal component of the corresponding axial-mode displacement is $|\Delta l_r|\sin\alpha$. The two symmetric reinforcements  produce the total width change
\begin{equation}
\delta W_{\mathrm{ax}}
\simeq
2|\Delta l_r|\sin\alpha
=
2\varphi|\delta H|\cos\alpha\sin\alpha.
\label{eq:RAC_axial_kinematics_app}
\end{equation}
Using the undeformed cell height and width, the engineering strains are
\begin{equation}
\epsilon_{\mathrm{eng}|y}^{\mathrm{RAC}}
=
-\frac{|\delta H|}{l\cos\theta},
\qquad
\epsilon_{\mathrm{eng}|x}^{\mathrm{RAC}}
\simeq
\frac{2\varphi|\delta H|\cos\alpha\sin\alpha}
{2h-l\sin\theta}.
\label{eq:RAC_engineering_strains_app}
\end{equation}
Consequently,
\begin{equation}
\nu_{yx}^{\mathrm{RAC}}
=
-\frac{\epsilon_{\mathrm{eng}|x}^{\mathrm{RAC}}}
{\epsilon_{\mathrm{eng}|y}^{\mathrm{RAC}}}
\simeq
\frac{2\varphi l\cos\theta\cos\alpha\sin\alpha}
{2h-l\sin\theta}
=
\frac{2\varphi\cos\theta\cos\alpha\sin\alpha}
{2\bar h-\sin\theta}.
\label{eq:nu_RAC_app}
\end{equation}
Thus, the residual Poisson's ratio does not originate from the re-entrant bending mechanism; it is a leading-order axial-projection contribution introduced by the bonded reinforcements. The complete lateral response remains governed by the coupled deformation of the bonded frame.

\noindent\emph{Strain energy and modulus:}
The bonded RAC is a multi-degree-of-freedom frame, and its complete bending energy depends on the coupled translations and rotations of the bonded joints. It cannot  be expressed uniquely in terms of the single generalized rotation used for AC. A compact estimate of the stretching-dominated stiffness scale can nevertheless be obtained from the axial deformation of the re-entrant and reinforced struts.

Projecting the imposed vertical displacement onto the re-entrant strut gives the axial shortening $|\Delta l|\simeq|\delta H|\cos\theta$. Together with Eq.~\eqref{eq:RAC_reinforcement_shortening_app}, the axial strain energy is approximated as
\begin{equation}
U_{\mathrm{ax}}
=
\frac{EA}{2l}
|\delta H|^2\cos^2\theta
+
\frac{E_rA_r}{l_r}
\varphi^2|\delta H|^2\cos^2\alpha,
\label{eq:RAC_axial_energy_app}
\end{equation}
where the second term includes the two symmetric reinforced struts. Writing
\begin{equation}
U_{\mathrm{ax}}
=
\frac{1}{2}
K^{\mathrm{RAC}}_{\mathrm{ax}}
|\delta H|^2
\end{equation}
gives
\begin{equation}
K^{\mathrm{RAC}}_{\mathrm{ax}}
=
\frac{EA}{l}\cos^2\theta
+
\frac{2E_rA_r}{l_r}
\varphi^2\cos^2\alpha.
\label{eq:RAC_axial_stiffness_app}
\end{equation}
Using Eq.~\eqref{eq:macroscopic_measures_app}, the corresponding stretching-dominated modulus estimate is
\begin{equation}
E_{y}^{\mathrm{RAC}}
\simeq
\frac{l\cos\theta}
{b(2h-l\sin\theta)}
K^{\mathrm{RAC}}_{\mathrm{ax}}.
\label{eq:Ey_RAC_app}
\end{equation}
Using the nondimensional parameters defined in Section~\ref{sec:theory_frame}, together with $A=bt$ and $A_r=bt_r$, gives
\begin{equation}
\frac{E_{y}^{\mathrm{RAC}}}{E}
\simeq
\frac{\cos\theta}
{2\bar h-\sin\theta}
\left[
\bar t\cos^2\theta
+
2\frac{E_r}{E}
\frac{\bar t_r}{\bar l_r}
\varphi^2\cos^2\alpha
\right].
\label{eq:Ey_RAC_nondim}
\end{equation}
Eq.~\eqref{eq:Ey_RAC_nondim} shows that the leading stretching contribution varies linearly with the relative thickness $\bar t$ and depends on the reinforcement geometry. Because coupled bending, rotational restraint at the bonded intersections, and deformation of the horizontal members are not included, this expression identifies the dominant stiffness scaling rather than providing a quantitative prediction of the RAC modulus.

\newpage
\bibliographystyle{elsarticle-num.bst} 
\bibliography{reference_clean}
\end{document}